\documentclass[lettersize,journal]{IEEEtran}
\usepackage{amsmath,amsfonts}
\usepackage{algorithmic}
\usepackage{algorithm}
\usepackage{array}
\usepackage[caption=false,font=footnotesize,labelfont=sf,textfont=sf]{subfig}
\usepackage{textcomp}
\usepackage{stfloats}
\usepackage{url}
\usepackage{verbatim}
\usepackage{graphicx}
\usepackage{cite}
\usepackage{xcolor}
\usepackage[normalem]{ulem}
\begin{document}

\title{FoCI-UniX: A Unified Foundation Model for Cross-Band 

CSI Reconstruction}

\author{Zihang Zeng, Hongpu Zhang, Shu Sun, \textit{Senior Member, IEEE}, Ruifeng Gao, \textit{Member, IEEE}, 

Tongjia Zhang, and Feng Yang, \textit{Member, IEEE}

\thanks{An earlier version of this paper was presented in part at the 2026 IEEE/CIC International Conference on Communications in China [DOI: 10.1109/ICCCWorkshops70794.2026.11796935]\cite{icccwksp}. The substantial technical extensions to the conference version are detailed in Section~\ref{subsec:contri}}
\thanks{Z. Zeng and H. Zhang contributed equally to this work.}
\thanks{Z. Zeng, H. Zhang, S. Sun, T. Zhang, and F. Yang are with the School of Information
Science and Electronic Engineering, Shanghai Jiao Tong University,
Shanghai
200240,
China
(e-mails:
\{tarjan\_zeng, hpzhangz, shusun, Mir2712, yangfeng\}@sjtu.edu.cn).}
\thanks{R. Gao is with the School of Transportation and Civil Engineering,
Nantong University, Nantong 226019, China (e-mail: grf@ntu.edu.cn).}
}


\maketitle

\begin{abstract}
Acquiring dense multi-band channel state information (CSI) requires substantial pilot overhead. We propose FoCI-UniX, a foundation model that reconstructs dense, complex-valued target-band CSI from source-band CSI and sparse, noisy target-band pilots using one set of weights across heterogeneous band pairs. A shared Transformer conditioned on radio-frequency (RF) metadata encodes both observations on a common delay-angle grid, and a cross-attention decoder uses source-band features to query target-pilot features. We establish when the delay-angle transform is invertible and characterize the aliasing induced by uniform pilot sampling. We pretrain the model to recover dense single-band CSI from sparse pilots, then fine-tune it across bands with varying pilot densities and independent noise on both inputs. At a pilot density of 1/8 with source and nominal target-pilot signal-to-noise ratios of 15 dB, FoCI-UniX reduces normalized mean-square error by 3.03 dB on average relative to the strongest baseline for each of six band pairs. It generalizes to two held-out combinations of known bands without further training. The pretrained backbone adapts to multi-rate CSI feedback and target-band beam prediction. Using only source-band CSI and RF metadata, the predictor achieves 91.3\% top-1 accuracy on the Los Angeles test set.

\end{abstract}


\section{Introduction}
\label{sec:intro}
\IEEEPARstart{F}{uture} cellular networks are expected to operate across multiple frequency bands, using sub-6 GHz spectrum for wide-area coverage and millimeter-wave (mmWave) spectrum for its wide bandwidths~\cite{mmwave}. The upper mid-band (7.125–24.25 GHz), often referred to as frequency range 3 (FR3), is also being explored for 6G~\cite{fr3vision,fr3channel}. A base station (BS) operating across these bands may use co-located arrays with different antenna counts and subcarrier grids. At higher carrier frequencies, larger arrays provide greater beamforming gain~\cite{overview}, while wider transmission bandwidths can accommodate more active subcarriers. As the number of antenna–subcarrier coefficients grows, a fixed pilot budget leaves a smaller fraction of the channel directly observed~\cite{CEM}. Acquiring dense channel state information (CSI) independently in each band therefore becomes increasingly difficult.

Multi-band operation also offers an opportunity. Bands that share a site and a propagation environment are shaped by the same scatterers, giving rise to dominant propagation paths with similar delays and directions across bands. Out-of-band information has been exploited in this way to select mmWave beams from sub-6~GHz channels~\cite{oob,sub6beam} and to infer the channel of one frequency from another without explicit feedback~\cite{ELN}. The correspondence, however, is only partial. Path gains, array responses, delay resolutions, and array geometries all depend on the band~\cite{oob,marine}, and paths that are resolvable in a wide, large-aperture band may merge in a narrow, small-aperture one. A source-band channel alone therefore does not determine the target-band channel, whereas a few target-band pilots alone are too sparse to resolve it. Thus we focus on cross-band
CSI reconstruction, in which dense, complex target-band CSI
is recovered jointly from source-band CSI and sparse, noisy
target-band pilots. 

Cross-band CSI reconstruction poses three challenges for models trained separately for each band pair. First, the inputs are heterogeneous: different bands have different numbers of subcarriers and antennas, hence a model built for one source--target pair cannot even accept the tensors of another. Second, the two inputs play asymmetric roles. The source CSI is dense but describes a different band, whereas the pilots describe the target band but are incomplete and noisy; the model must decide how much to trust each, and a fixed fusion rule fails when either input degrades. Third, deployment conditions vary. The same system may use different pilot densities, observe a noisy source band, or encounter band pairs that were never paired in training. Training one network per band pair, pilot pattern, and noise level multiplies data collection and maintenance costs.

These requirements match the motivation of wireless foundation models, which are pretrained once on large and diverse channel data and then adapted to many configurations and tasks~\cite{eng,cfmsurvey,wfmsurvey}. Existing foundation models, however, are designed around a single channel observation. Their tokenization typically follows the sampling grid of that observation, such that the number of tokens and the attention cost grow with the array and bandwidth~\cite{wifor}. Their pretraining objectives, such as masked reconstruction and contrastive alignment, are not specifically aligned with recovering a dense channel from a sparse pilot lattice. In addition, adapting them to cross-band CSI reconstruction therefore requires task-specific heads.

\subsection{Related Work}

\emph{Cross-band channel mapping.} The earliest out-of-band methods used sub-6~GHz spatial information to reduce mmWave beam training~\cite{oob}. Deep networks were later trained to predict mmWave beams and blockage directly from sub-6~GHz channels~\cite{sub6beam}, and PARAMOUNT improves the generalization of this mapping with an augmented angle--delay representation~\cite{paramount}. FusionNet is the setting closest to ours on the input side: it fuses the sub-6~GHz channel with mmWave pilots from a few active antennas, but its output is a beam index rather than the channel~\cite{fusionnet}. For channel extrapolation across frequency, R2F2 infers downlink channels from uplink measurements with a multipath model~\cite{ELN}, and deep networks map channels across antennas and frequencies~\cite{mapping,extrap}. More recently, CNN- and U-Net-based estimators have used sub-6~GHz channel information to aid mmWave channel estimation~\cite{pasic}, and multi-domain
fusion channel extrapolator maps estimated sub-6~GHz CSI to mmWave CSI with a multi-domain mixture-of-experts network~\cite{mdfce}. A physics-informed Transformer reconstructs a wideband response from partially observed sub-bands of a single carrier~\cite{mbcfr}. These methods address one fixed source--target configuration, and most of them either output a beam decision or use no target-band observation. In contrast, we reconstruct the full complex channel for many band pairs with one model, and we show that sparse target pilots are indispensable for doing so on our data.

\emph{Pilot-based channel estimation and learned CSI processing.} Classical estimators interpolate or regularize the channel from the pilot positions of the target band. Because mmWave and wideband channels consist of a few dominant paths, they are sparse in the joint angle--delay domain, which compressed-sensing estimators exploit to reduce the number of pilots~\cite{overview,CEM}. Learned estimators replace this step with convolutional or Transformer networks, such as U-Net-type models~\cite{unet} and AdaFortiTran, which conditions a Transformer estimator on the signal-to-noise ratio (SNR) and channel statistics~\cite{adafortitran}. A recent approach fuses the predictive prior of a pretrained foundation model with features extracted from sparse pilots to reduce the pilot overhead within a single band~\cite{pilotfm}. Learned CSI feedback compresses the downlink channel at the user equipment, from CsiNet~\cite{csinet} and CRNet~\cite{crnet} to ordered quantizers that support several feedback lengths with one model~\cite{ovq,ofsq}. These methods exploit only the band being estimated or compressed and, in most cases, a single fixed configuration. 

\emph{Wireless foundation models.} Wireless foundation models are pretrained on large, diverse collections of wireless data to learn representations that can be reused across tasks and system configurations~\cite{cfmsurvey,wfmsurvey}. LWM pretrains a Transformer on masked channel patches to produce task-agnostic embeddings~\cite{LWM,lwmfull}. WiFo pretrains a space--time--frequency masked autoencoder for channel prediction across heterogeneous configurations~\cite{WiFo}; WiFo-2 extends this direction to a generalist model for several system-design tasks~\cite{wifo2}, WiFo-R uses a recurrent representation whose size is decoupled from the input grid~\cite{wifor}, and WiFo-INR represents channels with implicit neural representations~\cite{wifoinr}. CSI-MAE applies masked autoencoding to frequency-domain CSI~\cite{csimae}, CSI-CLIP and CSI-CLIP++ align CSI with the channel impulse response by contrastive learning~\cite{csiclip,csiclippp}, ContraWiMAE combines masked and contrastive objectives in a multi-task model~\cite{MAL}, and a recent model adds a noise-plus-interference suppression stage for imperfect observations~\cite{filterattend}. The wireless foundation models reviewed above lack native support for pilot-aided cross-band CSI reconstruction. Adapting them to this task requires a mechanism that combines dense source-band CSI with sparse target-band pilots to recover the full complex-valued target-band channel.

\subsection{Contributions}
\label{subsec:contri}

To tackle the aforementioned challenges, we introduce \textbf{FoCI-UniX}, 
a \textbf{\underline{Uni}}fied foundation model for 
\textbf{\underline{cross}}-band CSI reconstruction, 
as part of the FoCI series of 
\textbf{\underline{Fo}}undation models toward wireless 
\textbf{\underline{C}}hannel \textbf{\underline{I}}ntelligence. 
The core contributions are as follows.
\begin{itemize}
\item \textbf{Foundation model for cross-band CSI reconstruction.} FoCI-UniX takes dense source-band CSI and sparse, noisy target-band pilots as its two native inputs. A single set of encoder and decoder weights reconstructs the full complex-valued target channel across multiple source--target band pairs and pilot densities.
\item \textbf{Common delay--angle representation for heterogeneous CSI.} We map channels with different antenna counts and subcarrier grids onto a fixed-size complex power--angle--delay spectrum (PADS) grid, so the model can pretrain on a large collection of heterogeneous CSI. We show that the transform preserves the full CSI when the delay and angle grid sizes cover the subcarrier and antenna counts, respectively, and that uniformly spaced pilots produce periodic replicas along the delay axis.
\item \textbf{RF conditioning and pilot-guided cross-attention.} Carrier frequency, bandwidth, and array size condition the shared encoder, while cross-attention lets source-band features query the target pilots for evidence of which propagation paths are present in the target band. The model transfers to two previously unseen combinations of known bands, and training with mixed pilot densities allows one model to operate at densities ranging from $1/4$ to $1/32$.
\item \textbf{Comprehensive cross-band reconstruction and downstream tasks validation.} At a pilot density of $1/8$ and 15~dB SNR for both the source CSI and the nominal target pilots, FoCI-UniX reduces normalized mean-square error (NMSE) by 3.03~dB on average relative to the strongest baseline for each of six supervised band pairs. A multi-rate CSI feedback codec built on the same backbone achieves the lowest NMSE at every tested feedback budget. Using only source-band CSI and RF metadata, the adapted encoder selects the strongest target-band beam with 91.3\% Top-1 accuracy, averaged over six band pairs on the LA test set at 15~dB source SNR.
\end{itemize}

Our 6-page conference paper~\cite{icccwksp} introduced a shared encoder–decoder for cross-band CSI reconstruction from dense source-band CSI and sparse target-band pilots. In this journal article, we establish the invertibility conditions for the PADS transform, relate PADS-domain and CSI-domain reconstruction errors, and characterize delay-domain aliasing under uniform pilot sampling. We extend fine-tuning to handle varying pilot densities and independent noise in the source CSI and target pilots. We also adapt the pretrained backbone for multi-rate CSI feedback and for predicting target-band beams from source-band CSI and RF metadata alone.

The rest of the paper is organized as follows. Section~\ref{sec:system} introduces the channel and observation models. Section~\ref{sec:method} presents the representation and the network, and Section~\ref{sec:training} describes training and downstream adaptation. Section~\ref{sec:exp_results} describes the datasets, specifies the experimental setup, and presents the reconstruction and downstream results. Section~\ref{sec:conclusion} concludes the paper.


\section{System Model and Problem Formulation}
\label{sec:system}
This section introduces the multi-band channel model and the target-pilot observation model, formulates cross-band CSI reconstruction, and defines the two downstream tasks.

\subsection{Downlink Channel Model}

We consider a BS serving a single-antenna user equipment (UE) over a set of
carrier bands $\mathcal{B}$. Paired source and target CSI correspond to the same UE position and acquisition time. For each band $b\in\mathcal{B}$, the BS is equipped
with a band-specific uniform planar array (UPA) and an orthogonal frequency division multiplexing (OFDM) numerology. These UPAs share the same BS site
but may have different array dimensions and carrier-dependent element spacings.
The UPA of band $b$ lies in the $x$--$z$ plane with $N_x^{(b)}$ columns and $N_z^{(b)}$ rows,
so that $N_t^{(b)}=N_x^{(b)}N_z^{(b)}$, and its OFDM grid has $N_c^{(b)}$
subcarriers with spacing $\Delta f^{(b)}$. The baseband offset and the frequency of subcarrier $n\in\{0,\ldots,N_c^{(b)}-1\}$ are
\begin{equation}
    \tilde{f}_n^{(b)}=\big(n-\lfloor N_c^{(b)}/2\rfloor\big)\Delta f^{(b)},\qquad
    f_n^{(b)}=f_c^{(b)}+\tilde{f}_n^{(b)},
\end{equation}
where $f_c^{(b)}$ is the carrier frequency. The center wavelength is
$\lambda_c^{(b)}=c_0/f_c^{(b)}$ with $c_0$ the speed of light, and the element spacing is $d^{(b)}=\lambda_c^{(b)}/2$ along both axes.

A propagation path $\ell$ has complex gain $\alpha_\ell^{(b)}$, delay $\tau_\ell$, and departure direction with zenith angle $\theta_\ell$ and azimuth angle $\phi_\ell$. Its direction cosines along the array axes are
\begin{equation}
    u_\ell=\sin\theta_\ell\cos\phi_\ell,\qquad v_\ell=\cos\theta_\ell,
\end{equation}
collected as $\mathbf{o}_\ell=(u_\ell,v_\ell)$. Using the centered element indices
$\bar{m}_x=m_x-(N_x^{(b)}-1)/2$ and $\bar{m}_z=m_z-(N_z^{(b)}-1)/2$,
the steering response at subcarrier $n$ and the channel between element $(m_x,m_z)$ and the UE are
\begin{align}
    [\mathbf{a}_n^{(b)}(\mathbf{o}_\ell)]_{m_x,m_z}
    &=
    \exp\!\Big(\!-\mathrm{j}2\pi\frac{f_n^{(b)}}{c_0}d^{(b)}
    \big(\bar{m}_x u_\ell+\bar{m}_z v_\ell\big)\Big), \\
    [\mathbf{h}_n^{(b)}]_{m_x,m_z}
    &=
    \sum_{\ell=1}^{L}
    \alpha_\ell^{(b)}
    e^{-\mathrm{j}2\pi f_{n}^{(b)}\tau_\ell}
    [\mathbf{a}_n^{(b)}(\mathbf{o}_\ell)]_{m_x,m_z}.
\end{align}
The array response is vectorized row by row with the element index
\begin{equation}
    \label{eq:vectorize}
    m=N_x^{(b)}m_z+m_x,\qquad m\in\{0,\ldots,N_t^{(b)}-1\},
\end{equation}
to form $\mathbf{h}_n^{(b)}\in\mathbb{C}^{N_t^{(b)}}$, and stacking all subcarriers gives
$\mathbf{H}^{(b)}=[\mathbf{h}_0^{(b)},\ldots,\mathbf{h}_{N_c^{(b)}-1}^{(b)}]^{\top} \in \mathbb{C}^{N_c^{(b)} \times N_t^{(b)}}$. Co-located bands
share similar path geometry
$\{(\tau_\ell,\mathbf{o}_\ell)\}$, while the path gains
$\alpha_\ell^{(b)}$, array dimensions, and numerology are band-dependent.

\subsection{Normalization and Pilot Observation Model}

Channel power varies widely between scenes and bands. Each scene--band pair is therefore normalized by two dataset-level scales, $s_H^{(b)}$ and $s_P^{(b)}$, which yield the normalized channel
\begin{equation}
    \label{eq:norm_csi}
    \bar{\mathbf{H}}^{(b)}=\frac{\mathbf{H}^{(b)}}{s_H^{(b)}s_P^{(b)}}.
\end{equation}
These scales are common to all samples of a scene--band pair, so the relative power between samples is preserved.

The target band $t$ is observed only through sparse, noisy pilots. Under a uniform
lattice with frequency stride $\kappa_f$ and antenna stride $\kappa_a$, the binary mask $\mathbf{M}_{\kappa_f,\kappa_a}\in\{0,1\}^{N_c^{(t)}\times N_t^{(t)}}$ has entries
\begin{equation}
    [\mathbf{M}_{\kappa_f,\kappa_a}]_{n,m}=
    \begin{cases}
    1, & n\bmod\kappa_f=0 \text{ and } m\bmod\kappa_a=0,\\
    0, & \text{otherwise},
    \end{cases}
\end{equation}
with pilot density $\rho=\|\mathbf{M}_{\kappa_f,\kappa_a}\|_0/(N_c^{(t)}N_t^{(t)})\approx1/(\kappa_f\kappa_a)$. The zero-filled pilot observation is
\begin{equation}
    \label{eq:pilot}
    \bar{\mathbf{H}}_{pilot}
    =
    \mathbf{M}_{\kappa_f,\kappa_a} \odot (\bar{\mathbf{H}}_t + \mathbf{N}),
\end{equation}
where $\mathbf{N}$ is complex white Gaussian noise at a prescribed SNR. The source band is also noisy; it is observed as $\tilde{\mathbf{H}}_s=\bar{\mathbf{H}}_s+\mathbf{N}_s$ with independent noise.


\subsection{Problem Formulation}

Co-located bands that share a propagation environment retain a similar
geometry-induced delay--angle structure while differing in carrier frequency,
array size, subcarrier grid, and per-path gains. We exploit this property in the following
setting: an easily sounded \emph{source} band $s$ assists the acquisition of a
costly \emph{target} band $t$, and our goal is to recover the dense target CSI
from the source observation together with sparse target-band pilots. Each band has the RF configuration
$(f_c^{(b)},N_c^{(b)},\Delta f^{(b)},N_t^{(b)})$, summarized by the RF prompt
$\mathbf{r}^{(b)}$. Given the normalized source CSI $\tilde{\mathbf{H}}_s$, the sparse
target pilots $\bar{\mathbf{H}}_{pilot}$, and the prompts
$\mathbf{r}_s, \mathbf{r}_t$, we learn a mapping $\mathcal{F}_{\Theta}$
that is shared across all pairs,
\begin{equation}
    \widehat{\bar{\mathbf{H}}}_t
    =
    \mathcal{F}_{\Theta}\!\big(
    \tilde{\mathbf{H}}_s,\, \bar{\mathbf{H}}_{pilot},\,
    \mathbf{r}_s,\, \mathbf{r}_t \big).
\end{equation}
The parameters are obtained by minimizing the normalized reconstruction error
\begin{equation}
    \label{eq:objective}
    \min_{\Theta}\;
    \frac{\mathbb{E}\big[\|\widehat{\bar{\mathbf{H}}}_t-\bar{\mathbf{H}}_t\|_F^2\big]}
    {\mathbb{E}\big[\|\bar{\mathbf{H}}_t\|_F^2\big]},
\end{equation}
where the expectations are taken over the supervised source--target pairs, the channel samples, and the noise.

\subsection{Downstream Tasks}
\label{sec:downstream_model}

Two further tasks use the same backbone. In \emph{CSI feedback}, the UE observes $\tilde{\mathbf{H}}=\mathbf{H}+\mathbf{N}$ in a single band and sends a packet $\mathbf{b}\in\{0,1\}^{B}$ over an error-free link. The BS recovers $\widehat{\mathbf{H}}$ from $\mathbf{b}$ and the known RF configuration, and the goal at each budget $B$ is
\begin{equation}
    \min\;\mathbb{E}\left[\|\widehat{\mathbf{H}}(\mathbf{b})-\mathbf{H}\|_F^2/\|\mathbf{H}\|_F^2\right].
\end{equation}
In \emph{source-only beam prediction}, the BS selects a target-band beam from the noisy source CSI and the known target configuration, with no target-band observation. For a target codebook $\{\mathbf{w}_k\}_{k=1}^{N_t^{(t)}}$ built as the Kronecker product of two discrete Fourier transform (DFT) codebooks, the gain of beam $k$ and the label are
\begin{equation}
    \label{eq:beam_gain}
    g_k=\frac{1}{N_c^{(t)}}\sum_{n=0}^{N_c^{(t)}-1}
    \big|(\mathbf{h}_n^{(t)})^{\top}\mathbf{w}_k^{*}\big|^2,\qquad
    k^{\star}=\arg\max_k g_k.
\end{equation}
Performance is measured by the Top-$K$ accuracy and the retained gain $g_{\hat{k}}/g_{k^{\star}}$ of the predicted beam $\hat{k}$.

\section{Proposed Model}
\label{sec:method}

\begin{figure*}[!t]
\centering
\includegraphics[width=0.9\textwidth]{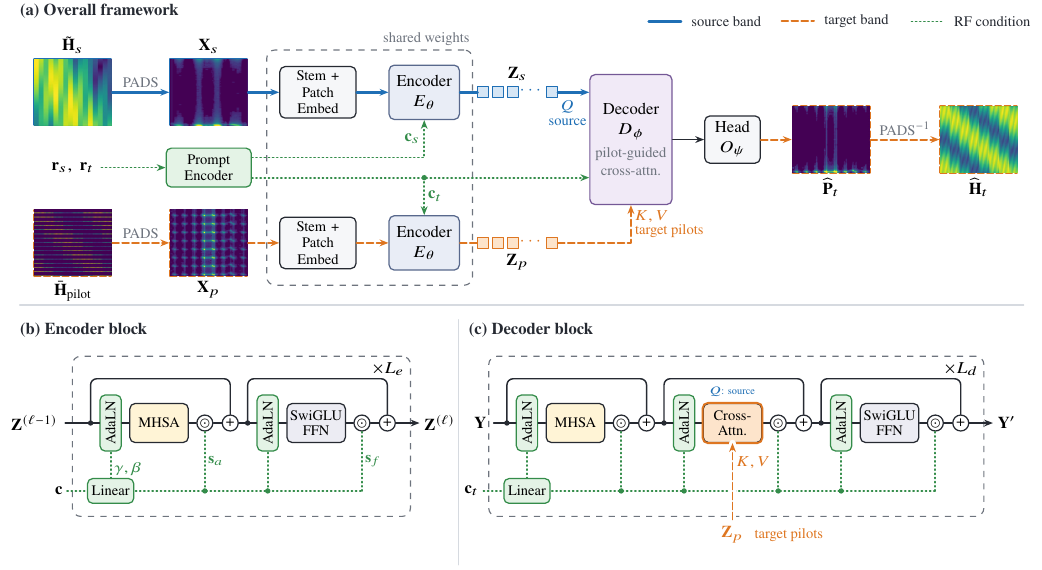}
\caption{Model architecture of the proposed method: (a) overall framework, (b) encoder block, and (c) decoder block.}
\label{fig:model_architecture}
\end{figure*}
In this section, we present the proposed 
network for cross-band CSI reconstruction. The model architecture, including
the overall data flow and the encoder and decoder blocks, is shown in
Fig.~\ref{fig:model_architecture}.

\subsection{Unified Power-Angle-Delay Spectrum Representation}
\label{sec:pads}

To place the band-dependent CSI matrices on a common grid, we map each of them to a fixed-size PADS. We retain the complex delay--angle coefficients to preserve both amplitude and phase. Let
$T_{\max}^{(b)}=1/\Delta f^{(b)}$ and define the delay and angular grids
\begin{align}
    \tau_i&=\frac{iT_{\max}^{(b)}}{H},\quad i=0,\ldots,H-1,\\
    u_j&=\frac{2j}{W}-1,\quad j=0,\ldots,W-1.
\end{align}
With $q_m=m-(N_t^{(b)}-1)/2$, the delay dictionary $\mathbf{W}_d^{(b)} \in \mathbb{C}^{H \times N_c^{(b)}}$ and the angular dictionary $\mathbf{W}_a^{(b)} \in \mathbb{C}^{N_t^{(b)} \times W}$ are
\begin{align}
    [\mathbf{W}_d^{(b)}]_{i,n}
    &=
    H^{-1/2}
    \exp\!\left(\mathrm{j}2\pi \tau_i \tilde{f}_n^{(b)}\right), \\
    [\mathbf{W}_a^{(b)}]_{m,j}
    &=
    (N_t^{(b)})^{-1/2}
    \exp\!\left(-\mathrm{j}\pi q_m u_j\right).
\end{align}
The scales in \eqref{eq:norm_csi} are the root mean square (RMS) values
\begin{align}
    s_H^{(b)}&=\sqrt{\mathbb{E}\big[|[\mathbf{H}^{(b)}]_{n,m}|^2\big]},\\
    s_P^{(b)}&=\sqrt{\tfrac{1}{2}\mathbb{E}\Big[\big|[\mathbf{W}_d^{(b)}(\mathbf{H}^{(b)}/s_H^{(b)})\mathbf{W}_a^{(b)}]_{i,j}\big|^2\Big]},
\end{align}
estimated per scene and band. The model input is then
\begin{align}
    \label{eq:pads}
    \bar{\mathbf{P}}^{(b)}
    &=
    \mathbf{W}_d^{(b)}
    \bar{\mathbf{H}}^{(b)}
    \mathbf{W}_a^{(b)}, \\
    \mathbf{X}^{(b)}
    &=
    \big[\Re(\bar{\mathbf{P}}^{(b)}),\,
    \Im(\bar{\mathbf{P}}^{(b)})\big]
    \in\mathbb{R}^{2\times H\times W},
\end{align}
whose real and imaginary entries have approximately unit variance. All bands thus share the same input grid.

\emph{Invertibility.} Since $H\geq N_c^{(b)}$ and $W\geq N_t^{(b)}$ for all bands, the dictionaries satisfy
\begin{equation}
    (\mathbf{W}_d^{(b)})^{\mathrm{H}}\mathbf{W}_d^{(b)}=\mathbf{I}_{N_c^{(b)}},\qquad
    \mathbf{W}_a^{(b)}(\mathbf{W}_a^{(b)})^{\mathrm{H}}=\frac{W}{N_t^{(b)}}\mathbf{I}_{N_t^{(b)}},
\end{equation}
so their pseudo-inverses have the closed forms $(\mathbf{W}_d^{(b)})^{\dagger}=(\mathbf{W}_d^{(b)})^{\mathrm{H}}$ and $(\mathbf{W}_a^{(b)})^{\dagger}=(N_t^{(b)}/W)(\mathbf{W}_a^{(b)})^{\mathrm{H}}$. The transform is therefore lossless, with $\bar{\mathbf{H}}^{(b)}=(\mathbf{W}_d^{(b)})^{\dagger}\bar{\mathbf{P}}^{(b)}(\mathbf{W}_a^{(b)})^{\dagger}$ and $\|\bar{\mathbf{P}}^{(b)}\|_F^2=(W/N_t^{(b)})\|\bar{\mathbf{H}}^{(b)}\|_F^2$. Because the grid is oversampled, however, a network output $\widehat{\mathbf{P}}$ need not lie in the range of the transform. Writing
\begin{align}
    \widehat{\mathbf{H}}&=(\mathbf{W}_d^{(b)})^{\dagger}\widehat{\mathbf{P}}(\mathbf{W}_a^{(b)})^{\dagger},\\
    \Pi(\widehat{\mathbf{P}})&=\mathbf{W}_d^{(b)}\widehat{\mathbf{H}}\mathbf{W}_a^{(b)},
\end{align}
the PADS-domain and CSI-domain errors are related by
\begin{equation}
    \label{eq:nmse_split}
    \frac{\|\widehat{\mathbf{P}}-\bar{\mathbf{P}}\|_F^2}{\|\bar{\mathbf{P}}\|_F^2}
    =
    \frac{\|\widehat{\mathbf{H}}-\bar{\mathbf{H}}\|_F^2}{\|\bar{\mathbf{H}}\|_F^2}
    +
    \frac{\|\widehat{\mathbf{P}}-\Pi(\widehat{\mathbf{P}})\|_F^2}{\|\bar{\mathbf{P}}\|_F^2}.
\end{equation}
The second term has no effect on the recovered CSI.

\emph{Sparsity.} Define the real kernel
$D_N(x)=\sum_{k=0}^{N-1}e^{-\mathrm{j}2\pi x(k-(N-1)/2)}=\sin(\pi Nx)/\sin(\pi x)$.
Under the narrowband array approximation $f_n^{(b)}\approx f_c^{(b)}$ in the steering response, the index relation $q_m=N_x\bar{m}_z+\bar{m}_x$ from \eqref{eq:vectorize} makes the PADS separable for each path:
\begin{align}
    \label{eq:sparsity}
    [\mathbf{W}_d\mathbf{H}\mathbf{W}_a]_{i,j}
    \approx{}&
    \frac{1}{\sqrt{HN_t}}
    \sum_{\ell=1}^{L}
    \alpha_\ell e^{-\mathrm{j}2\pi f_c\tau_\ell}
    e^{\mathrm{j}2\pi\epsilon\, x_{i\ell}}
    D_{N_c}(x_{i\ell}) \nonumber\\
    &\times
    D_{N_x}\!\Big(\frac{u_\ell+u_j}{2}\Big)
    D_{N_z}\!\Big(\frac{v_\ell+N_xu_j}{2}\Big),
\end{align}
where $x_{i\ell}=(\tau_i-\tau_\ell)\Delta f$ and $\epsilon=(N_c-1)/2-\lfloor N_c/2\rfloor$, with band indices omitted. Each path therefore concentrates around its own delay and around a few angular bins fixed by its direction cosines. Because $(\tau_\ell,u_\ell,v_\ell)$ are highly correlated across co-located bands, the locations of these peaks provide a reliable prior of the underlying geometry, from which the source band can contribute to the target band.

\emph{Pilot aliasing.} For a frequency-only lattice with $\kappa_f$ dividing $H$, the mask can be expanded as $[\mathbf{M}]_{n,m}=\kappa_f^{-1}\sum_{r=0}^{\kappa_f-1}e^{\mathrm{j}2\pi rn/\kappa_f}$. Substituting $n=\tilde{f}_n/\Delta f+\lfloor N_c/2\rfloor$ shows that each exponential shifts the delay grid by $rT_{\max}/\kappa_f$, which gives the exact relation
\begin{align}
    \label{eq:aliasing}
    &\big[\mathbf{W}_d(\mathbf{M}\odot\bar{\mathbf{H}})\mathbf{W}_a\big]_{i,j} \nonumber\\
    &\quad=
    \frac{1}{\kappa_f}\sum_{r=0}^{\kappa_f-1}
    e^{\mathrm{j}2\pi r\lfloor N_c/2\rfloor/\kappa_f}\,
    [\bar{\mathbf{P}}]_{(i+rH/\kappa_f)\bmod H,\,j}.
\end{align}
The phase factor equals one for all configurations used here. A uniform frequency lattice therefore folds the dense PADS into $\kappa_f$ equally spaced, equally weighted delay replicas, so that the pilot PADS retains the angular structure while the delay position of each path becomes ambiguous. The pilot pattern is thus embedded in the input and no explicit mask channel is used. An antenna lattice produces analogous replicas along the angular axis.

\subsection{Band-Aware Encoder}
\label{sec:encoder}

\emph{Tokenization.} A convolutional stem downsamples $\mathbf{X}\in\mathbb{R}^{2\times H\times W}$ by a factor of four. It consists of two $3\times3$ convolutions of stride two, with $32$ and $64$ output channels, followed by one $3\times3$ convolution of stride one with $64$ channels, each followed by group normalization and a sigmoid linear unit (SiLU). A convolutional patch embedding with kernel and stride $p_h\times p_w$ produces $N=HW/(16p_hp_w)$ tokens of dimension $D$, giving $N=64$ for $H=W=256$ and $p_h=p_w=8$. We prepend a learnable class token
$\mathbf{t}_{cls}\in\mathbb{R}^{D}$ and add a fixed two-dimensional
sinusoidal positional encoding $\mathbf{E}_{pos}\in\mathbb{R}^{(N+1)\times D}$,
\begin{equation}
    \mathbf{Z}^{0}
    =
    \big[\mathbf{t}_{cls};\,
    \mathrm{PatchEmbed}(\mathrm{Stem}(\mathbf{X}))\big]
    +\mathbf{E}_{pos}.
\end{equation}
The positional encoding concatenates sinusoidal row and column codes for each patch.

\emph{RF prompt.} To make these tokens band-aware, we summarize the RF configuration of band $b$
as
\begin{equation}
    \label{eq:prompt}
    \mathbf{r}^{(b)}
    =
    [\log_{10} f_c^{(b)}, \log_{10} N_c^{(b)}, \log_{10} \Delta f^{(b)}, \log_{10} N_t^{(b)}]^{\top},
\end{equation}
where $f_c^{(b)}$ and $\Delta f^{(b)}$ are in Hz. After a learnable layer normalization $\tilde{\mathbf{r}}=\mathrm{LN}(\mathbf{r}^{(b)})$, each entry is lifted by deterministic Fourier features,
\begin{equation}
    \boldsymbol{\varphi}(x)=\big[\sin(2^{k}\pi x),\,\cos(2^{k}\pi x)\big]_{k=0}^{K-1},
\end{equation}
with $K=16$, and a two-layer multilayer perceptron (MLP) yields the condition vector
\begin{equation}
    \mathbf{c}^{(b)}=
    \mathbf{W}_2\,\mathrm{SiLU}\Big(\mathbf{W}_1\big[\boldsymbol{\varphi}(\tilde{r}_1);\ldots;\boldsymbol{\varphi}(\tilde{r}_4)\big]\Big)
    \in\mathbb{R}^{D}.
\end{equation}

\emph{Conditioning.} Every Transformer sub-layer receives $\mathbf{c}^{(b)}$ through
adaptive layer normalization (AdaLN)~\cite{dit},
\begin{equation}
    \mathrm{AdaLN}(\mathbf{Y};\boldsymbol{\gamma},\boldsymbol{\beta})
    =
    (\mathbf{1}+\boldsymbol{\gamma})
    \odot
    \mathrm{LN}_0(\mathbf{Y})
    +
    \boldsymbol{\beta},
\end{equation}
where $\mathrm{LN}_0$ is a layer normalization without learnable parameters. A linear projection of $\mathrm{SiLU}(\mathbf{c})$ generates a scale $\boldsymbol{\gamma}$, shift $\boldsymbol{\beta}$, and residual gate $\mathbf{s}$ in $\mathbb{R}^{D}$ for each sub-layer. The projection is zero-initialized, so every block starts as an identity mapping. The carrier frequency, bandwidth, and array size therefore reshape
the feature statistics of each sub-layer.

\emph{Encoder block.} Each of the $L_e$ blocks applies standard multi-head self-attention~\cite{attn} followed by a SwiGLU feed-forward network (FFN). Each sub-layer takes an AdaLN-normalized input and adds its output through the condition-dependent residual gate $\mathbf{s}$. A final layer normalization gives $\mathbf{Z}=\mathrm{LN}(\mathbf{Z}^{L_e})$. The attention heads and FFN width are specified in Table~\ref{tab:model_config}.

\emph{Shared weights.} The encoder $E_{\theta}$ handles both inputs: it processes the source PADS
$\mathbf{X}_s$ under the source condition and the sparse target-pilot PADS
$\mathbf{X}_p$, obtained from \eqref{eq:pads} with $\bar{\mathbf{H}}_{pilot}$ in place of $\bar{\mathbf{H}}$, under the target condition,
\begin{equation}
    \mathbf{Z}_s = E_{\theta}(\mathbf{X}_s,\mathbf{c}_s),\qquad
    \mathbf{Z}_p = E_{\theta}(\mathbf{X}_p,\mathbf{c}_t),
\end{equation}
with $\mathbf{Z}_s,\mathbf{Z}_p\in\mathbb{R}^{(N+1)\times D}$. Weight sharing
places the source and pilot features in a common token space that the decoder
can fuse directly, while the prompt specializes the same weights to each band.

\subsection{Pilot-Guided Decoder}

The decoder starts from the encoded source sequence
$\mathbf{Y}^{0}=\mathbf{Z}_s$ and uses the target-pilot sequence
$\mathbf{Z}_p$ as a fixed cross-attention context. Since the output belongs to
the target band, every decoder block is conditioned on $\mathbf{c}_t$. Each block applies gated self-attention, cross-attention, and an FFN, with a separate AdaLN scale, shift, and residual gate for each sub-layer. Writing $\mathbf{Y}'$ for the output of self-attention, the cross-attention update is
\begin{equation}
    \label{eq:cross}
    \mathbf{Y}''
    =
    \mathbf{Y}'
    + \mathbf{s}_x \odot
    \mathrm{MHA}\big(\mathrm{AdaLN}(\mathbf{Y}';\boldsymbol{\gamma}_x,\boldsymbol{\beta}_x),\,\mathbf{Z}_p,\,\mathbf{Z}_p\big).
\end{equation}
Here $\mathrm{MHA}(\mathbf{Q},\mathbf{K},\mathbf{V})$ denotes multi-head attention: queries come from the source stream and keys and values from the target pilots. The FFN then updates the fused sequence. The fixed pilot context provides target-band evidence at every block, and the decoder output is $\mathbf{Y}=\mathrm{LN}(\mathbf{Y}^{L_d})$.

The output head $O_{\psi}$ discards the class token, reshapes the patch tokens to their $\sqrt{N}\times\sqrt{N}$ grid, and upsamples them by a pixel shuffle of factor $\varrho=4p_h=32$,
\begin{equation}
    \widehat{\mathbf{X}}_t=
    \mathrm{PixelShuffle}_{\varrho}\Big(\mathrm{Conv}_{1\times1}^{D\to2\varrho^2}\big(\mathrm{Reshape}(\mathrm{LN}(\mathbf{Y}_{1:N}))\big)\Big),
\end{equation}
which gives $\widehat{\mathbf{X}}_t\in\mathbb{R}^{2\times H\times W}$. Its two channels form the complex spectrum $\widehat{\mathbf{P}}_t$, and the fixed pseudo-inverses map it back to CSI:
\begin{equation}
    \label{eq:inverse}
    \widehat{\bar{\mathbf{H}}}_t
    =
    (\mathbf{W}_d^{(t)})^{\dagger}\,
    \widehat{\mathbf{P}}_t\,
    (\mathbf{W}_a^{(t)})^{\dagger}.
\end{equation}

\subsection{Complexity Analysis}
\label{sec:complexity_analysis}

Fine-tuning and inference run the encoder twice, while the decoder runs self-attention and cross-attention in each block. Counting pairwise token interactions, the attention cost per sample scales as
\begin{equation}
    C_{\mathrm{attn}}=\mathcal{O}\big((L_e+L_d)N^2D\big),
\end{equation}
and the FFN and linear projections add a term that is linear in $N+1$. The number of tokens does not depend on $N_c^{(b)}$ or $N_t^{(b)}$, since the PADS grid is fixed. 


\section{Training and Downstream Adaptation}
\label{sec:training}

\subsection{Two-Stage Training}

Both stages reuse the same encoder $E_{\theta}$, decoder $D_{\phi}$, output head $O_{\psi}$, and prompt encoder, differing in their inputs and supervision domains. All parameters are updated in both stages; optimization settings are given in Table~\ref{tab:train_hparams}.

The first stage is \emph{pilot-densification pretraining}. For a dense sample of band $b$, we draw a frequency stride $\kappa_f$ uniformly from $\mathcal{K}_{pt}=\{1,4,8,16,32\}$ and an SNR uniformly from $[10,20]$~dB, form the noisy lattice observation by \eqref{eq:pilot}, and transform it to the pilot PADS $\mathbf{X}_{pilot}^{(b)}$. The decoder receives the same tokens as both query and context,
\begin{align}
    \mathbf{Z}^{(b)}&=E_{\theta}(\mathbf{X}_{pilot}^{(b)},\mathbf{c}^{(b)}),\\
    \widehat{\mathbf{X}}^{(b)}
    &=
    O_{\psi}\big(D_{\phi}(\mathbf{Z}^{(b)},\mathbf{Z}^{(b)},\mathbf{c}^{(b)})\big).
\end{align}
The target is the dense PADS $\mathbf{X}^{(b)}$, and the loss is the batch-aggregated PADS-domain
NMSE over a batch $\mathcal{I}$,
\begin{equation}
    \mathcal{L}_{pt}
    =
    \frac{\sum_{i\in\mathcal{I}}\|\widehat{\mathbf{X}}_i-\mathbf{X}_i\|_F^2}
    {\sum_{i\in\mathcal{I}}\|\mathbf{X}_i\|_F^2}.
\end{equation}

The second stage is \emph{cross-band fine-tuning}. For each paired sample, the source band provides the dense PADS
$\mathbf{X}_s$, while the target band provides the pilot PADS
$\mathbf{X}_p$ and the dense CSI supervision,
\begin{equation}
    \widehat{\mathbf{X}}_t
    =
    O_{\psi}\big(
    D_{\phi}(E_{\theta}(\mathbf{X}_s,\mathbf{c}_s),\,
    E_{\theta}(\mathbf{X}_p,\mathbf{c}_t),\,\mathbf{c}_t)\big).
\end{equation}
The prediction is mapped to CSI by \eqref{eq:inverse}, and the loss is evaluated in the CSI domain,
\begin{equation}
    \mathcal{L}_{ft}
    =
    \frac{\sum_{i\in\mathcal{I}}\|\widehat{\bar{\mathbf{H}}}_{t,i}-\bar{\mathbf{H}}_{t,i}\|_F^2}
    {\sum_{i\in\mathcal{I}}\|\bar{\mathbf{H}}_{t,i}\|_F^2},
\end{equation}
which, by \eqref{eq:nmse_split}, excludes the out-of-range component of the PADS output. For multi-pair training, each
batch contains a single frequency pair.

\subsection{Mixed-Density and Dual-Noise Training}
\label{sec:mixed_training}

To serve several pilot densities with one set of weights, the fine-tuning stride can be drawn per batch, $\kappa_f\sim\mathcal{U}(\mathcal{K}_{mix})$ with $\mathcal{K}_{mix}=\{4,8,16,32\}$. No stride embedding or mask input is added, in line with \eqref{eq:aliasing}. Under dual-noise training, the source and target observations are corrupted independently, with per-sample SNR drawn uniformly from $[10,20]$~dB with the SNR measured over the observed positions, while the labels remain clean. The checkpoint minimizes the equal-stride linear average
\begin{equation}
    \mathcal{S}=\frac{1}{|\mathcal{K}_{mix}|}\sum_{\kappa\in\mathcal{K}_{mix}}\mathrm{NMSE}_{\kappa}
\end{equation}
on the validation set at fixed SNR. Algorithm~\ref{alg:training} summarizes the two stages.

\begin{algorithm}[!t]
\caption{Two-Stage Training}
\footnotesize
\label{alg:training}
\begin{algorithmic}[1]
\STATE \textbf{Pretraining:} for each single-band batch, draw $\kappa_f\in\mathcal{K}_{pt}$ and $S\in[10,20]$~dB per sample
\STATE Form $\mathbf{X}_{pilot}$ by \eqref{eq:pilot} and \eqref{eq:pads}
\STATE Update $(\theta,\phi,\psi)$ and the prompt encoder on $\mathcal{L}_{pt}$
\STATE Keep the checkpoint with the lowest validation PADS NMSE
\STATE \textbf{Fine-tuning:} initialize all modules from pretraining
\FOR{each batch of one source--target pair}
\STATE Draw $\kappa_f$: fixed, or from $\mathcal{K}_{mix}$ per batch
\STATE Draw target SNR, and source SNR under dual-noise training
\STATE Form $\mathbf{X}_s$ and $\mathbf{X}_p$; predict $\widehat{\bar{\mathbf{H}}}_t$ by \eqref{eq:inverse}
\STATE Update all parameters on $\mathcal{L}_{ft}$
\ENDFOR
\end{algorithmic}
\end{algorithm}

\subsection{Adaptation to CSI Feedback}
\label{sec:feedback_method}

We adapt the reconstruction backbone for CSI feedback by placing the prompt encoder and $E_{\theta}$ at the UE, and the prompt encoder, $D_{\phi}$, and $O_{\psi}$ at the BS. Two trainable affine projections bridge the encoder tokens and the quantized latent. All modules are jointly optimized for CSI feedback.

\emph{UE compression.} The UE normalizes its observation $\tilde{\mathbf{H}}$ by the sample RMS $a=\|\tilde{\mathbf{H}}\|_F/\sqrt{N_cN_t}$, applies the PADS transform to obtain $\mathbf{X}_{fb}$. The $N$ encoder patch tokens $\mathbf{Z}=[E_{\theta}(\mathbf{X}_{fb},\mathbf{c})]_{1:N}$ are compressed into
\begin{equation}
    \label{eq:feedback_latent}
    \mathbf{z}=\tanh\!\big(C_{\omega}(\operatorname{vec}(\mathrm{LN}(\mathbf{Z})))\big)
    \in[-1,1]^d,
\end{equation}
where $C_{\omega}$ maps $ND$ features to $d=320$ entries. Each entry is uniformly quantized to $q=4$ bits. Only the first $K$ entries and a $B_a=16$ bit logarithmic RMS code are transmitted, giving
\begin{align}
    \label{eq:feedback_budget}
    B(K)&=qK+B_a,\\
    \tilde{\mathbf{z}}_K&=[\mathcal{Q}_q(\mathbf{z}_{1:K});\,\mathbf{0}_{d-K}],
\end{align}
where $\mathcal{Q}_q$ includes quantization and dequantization. Training uses a straight-through estimator for quantization.

\emph{BS reconstruction.} The received latent $\tilde{\mathbf{z}}_K$ is expanded to $N$ tokens, augmented with a learned class token and positional encoding to form $\mathbf{T}_K$. Conditioned on $\mathbf{c}$, the BS reconstructs
\begin{equation}
    \widehat{\mathbf{X}}_K
    =O_{\psi}\big(D_{\phi}(\mathbf{T}_K,\mathbf{T}_K,\mathbf{c})\big).
\end{equation}
Both decoder streams use the received latent. The reconstructed CSI $\widehat{\mathbf{H}}_K$ is obtained by undoing the fixed scaling, applying the inverse PADS transform in \eqref{eq:inverse}, and restoring the decoded RMS.

\emph{Multi-rate adaptation.} Following a full-budget warmup, each training sample uniformly draws $K$ from the six prefix lengths in Section~\ref{sec:feedback_results}. This encourages an ordered latent representation, as earlier entries are used more frequently. Training minimizes the per-sample CSI NMSE in Section~\ref{sec:downstream_model}, accounting for RMS quantization. For noisy observations, an additional adaptation stage samples the observation SNR while using clean CSI as the reconstruction target.

\subsection{Adaptation to Source-Only Beam Prediction}
\label{sec:beam_method}

For beam prediction, the source prompt encoder and $E_{\theta}$ are initialized from the reconstruction checkpoint and connected to a new classification head. The $N$ patch tokens of the source band CSI are averaged to give a fixed-size feature. The target metadata $\mathbf{m}_t\in\mathbb{R}^{6}$ extends the four-entry RF prompt $\mathbf{r}_t$ with $\log_{10}N_z^{(t)}$ and $\log_{10}N_x^{(t)}$, describing the array rows and columns. A metadata MLP and the pooled source feature feed the shared classifier:
\begin{align}
    \bar{\mathbf{z}}&=\frac{1}{N}\sum_{i=1}^{N}[E_{\theta}(\mathbf{X}_s,\mathbf{c}_s)]_{i},\\
    \mathbf{l}&=\mathrm{MLP}_h\big([\mathrm{LN}(\bar{\mathbf{z}});\,\mathrm{MLP}_m(\mathbf{m}_t)]\big)\in\mathbb{R}^{N_{\max}}.
\end{align}
Here $N_{\max}$ is the largest target-codebook size among the supported pairs. For a pair with $N_t^{(t)}$ beams, logits beyond that codebook are set to $-\infty$ before the softmax and Top-$K$ selection. This lets one output head serve different array sizes while the target metadata specifies the requested band. Inference uses source CSI and RF metadata; the clean target channel supplies only the training label $k^{\star}$ in \eqref{eq:beam_gain}.

End-to-end adaptation jointly optimizes the encoder, prompt encoder, and classifier using cross-entropy loss, with a smaller learning rate for pretrained modules. For linear probing, the encoder and prompt encoder are frozen, and a separate linear classifier is trained on the pooled source tokens for each pair.

\section{Experimental Results}
\label{sec:exp_results}

\subsection{Dataset Generation}

We use three sources of far-field CSI~\cite{Far}. The ray-tracing (RT) dataset\footnote{\url{https://github.com/Zetahp/RT-Datasets}} was generated with Sionna RT~\cite{sionna}. We constructed the Los Angeles (LA) scene and used OpenStreetMap~\cite{osm} maps for three scenes at Shanghai Jiao Tong University: Biomedical Engineering Buildings (BME), Dong 4 Area (D4), and East Middle Buildings (EMB). The 3GPP dataset uses stochastic channels generated with QuaDRiGa~\cite{quad}, and the DeepMIMO channels are drawn from the city and campus datasets~\cite{deepmimo}. Table~\ref{tab:dataset_composition} lists the scenes, sample counts per band, and CSI configurations.

\begin{table*}[!t]
\caption{Dataset composition, samples per band, and CSI configuration.}
\label{tab:dataset_composition}
\centering
\footnotesize
\setlength{\tabcolsep}{3pt}
\renewcommand{\arraystretch}{1.3}

\begin{tabular}{@{}
>{\centering\arraybackslash}m{0.090\textwidth}
>{\centering\arraybackslash}m{0.250\textwidth}
>{\centering\arraybackslash}m{0.080\textwidth}
>{\centering\arraybackslash}m{0.080\textwidth}
>{\centering\arraybackslash}m{0.050\textwidth}
>{\centering\arraybackslash}m{0.050\textwidth}
>{\centering\arraybackslash}m{0.090\textwidth}
>{\centering\arraybackslash}m{0.070\textwidth}
>{\centering\arraybackslash}m{0.100\textwidth}
@{}}
\hline
\textbf{Source} & \textbf{Dataset scenes} & \textbf{Band (GHz)} & \textbf{Samples} & \textbf{$N_c$} & \textbf{$N_t$} & \textbf{$\Delta f$ (kHz)} & \textbf{UPA} & \textbf{Test scene} \\
\hline

&
& 2.4 & 203K & 64 & 16 & 60 & $4{\times}4$ & \\
\cline{3-8}
&
& 3.5 & 203K & 64 & 16 & 90 & $4{\times}4$ & \\
\cline{3-8}
RT
& BME, D4, EMB, LA
& 15 & 203K & 128 & 32 & 90 & $8{\times}4$ & EMB \\
\cline{3-8}
&
& 28 & 203K & 128 & 64 & 180 & $8{\times}8$ & \\
\cline{3-8}
&
& 40 & 203K & 128 & 64 & 180 & $8{\times}8$ & \\
\hline

&
& 2.4 & 300K & 64 & 16 & 60 & $4{\times}4$ & \\
\cline{3-8}
3GPP
& UMa, RMa, InH, InF, UMi
& 3.5 & 300K & 64 & 16 & 90 & $4{\times}4$ & InH \\
\cline{3-8}
&
& 15 & 300K & 128 & 32 & 90 & $8{\times}4$ & \\
\cline{3-8}
&
& 28 & 300K & 128 & 64 & 180 & $8{\times}8$ & \\
\hline

DeepMIMO
& City 0--19 except 4; ASU campus at 3.5 GHz
& 3.5 & 1,385K & 64 & 16 & 90 & $4{\times}4$ & City 0/5/15 \\
\cline{3-8}
&
& 28 & 1,303K & 128 & 64 & 180 & $8{\times}8$ & \\
\hline
\end{tabular}
\end{table*}

Pretraining uses single-band CSI, with EMB and DeepMIMO city~0 used for validation. Fine-tuning uses six frequency pairs from 22 scenes, with 5\% of each pair held out for validation. Reconstruction testing uses EMB, indoor hotspot (InH), and DeepMIMO city 0, 5, and 15, which are excluded from fine-tuning. The RMS scales $s_H^{(b)}$ and $s_P^{(b)}$ are estimated from up to 5000 samples per scene and band and reused across splits.

\subsection{Experimental Setup}
\label{sec:exp_setup}

\subsubsection{Network Architecture}
The default B model implements the architecture in Section~\ref{sec:method} with 40.7M parameters. The tokenizer maps the two-channel $256\times256$ PADS grid to 64 patch tokens and prepends a class token. The encoder and decoder each have six layers with embedding dimension 384. Table~\ref{tab:model_config} lists the full configuration.

\begin{table}[!t]
\caption{Network configuration.}
\label{tab:model_config}
\centering
\footnotesize
\setlength{\tabcolsep}{4pt}
\renewcommand{\arraystretch}{1.3}
\begin{tabular}{@{}
>{\centering\arraybackslash}m{0.50\linewidth}
>{\centering\arraybackslash}m{0.42\linewidth}
@{}}
\hline
\textbf{Item} & \textbf{Value} \\
\hline
PADS size $2\times H\times W$ & $2{\times}256{\times}256$ \\
RF prompt dim. / Fourier bands $K$ & 4 / 16 \\
Stem downsampling & $4{\times}$ \\
Patch size $p_h\times p_w$ & $8\times8$ \\
Tokens $N+1$ & 65 \\
Embed. dim. $D$ & 384 \\
Attn. heads & 6 \\
FFN hidden width & 1024 \\
Enc. / Dec. depth $L_e / L_d$ & 6 / 6 \\
Output upsampling $\varrho$ & 32 \\
Params. & 40.7M \\
\hline
\end{tabular}
\end{table}

\subsubsection{Training Strategy}
We pretrain the model for 20 epochs on single-band pilot densification with PADS-domain NMSE, then fine-tune it for 150 epochs on cross-band reconstruction with CSI-domain NMSE. Fine-tuning uses six frequency pairs: $2.4\rightarrow15$, $2.4\rightarrow28$, $3.5\rightarrow15$, $3.5\rightarrow28$, $15\rightarrow28$, and $15\rightarrow40$~GHz. We reserve $2.4\rightarrow40$ and $3.5\rightarrow40$~GHz for zero-shot evaluation.

Both stages use AdamW with linear warmup, cosine learning-rate decay, gradient clipping at 1.0, and single-precision floating-point arithmetic. The pilot SNR is sampled from 10--20~dB. Table~\ref{tab:train_hparams} gives the learning rates, batch sizes, and pilot strides for each stage. Fine-tuning uses a global batch size of 256 across four GPUs.

\begin{table}[!t]
\caption{Training configuration.}
\label{tab:train_hparams}
\centering
\footnotesize
\setlength{\tabcolsep}{4pt}
\renewcommand{\arraystretch}{1.3}
\begin{tabular}{@{}
>{\centering\arraybackslash}m{0.26\linewidth}
>{\centering\arraybackslash}m{0.28\linewidth}
>{\centering\arraybackslash}m{0.38\linewidth}
@{}}
\hline
\textbf{Item} & \textbf{Pretraining} & \textbf{Fine-tuning} \\
\hline
Loss & PADS NMSE & CSI NMSE \\
Optimizer & AdamW & AdamW \\
Epochs & 20 & 150 \\
Batch size & 512 & 256 \\
Learning rate & $2{\times}10^{-4}$ & $1.5{\times}10^{-4}$ \\
Weight decay & 0.05 & 0.01 \\
Warmup steps & 2000 & 500 \\
Grad. clipping & 1.0 & 1.0 \\
Stride $(\kappa_f,\kappa_a)$ & $\{1,4,8,16,32\}{\times}1$ & $\{4,8,16,32\}{\times}1$ \\
Pilot SNR & 10--20 dB & 10--20 dB \\
\hline
\end{tabular}
\end{table}

\subsubsection{Baselines}
\label{sec:baselines}
We compare four task-specific methods and four pretrained foundation models for dense target-band CSI reconstruction.
\begin{itemize}
    \item \textbf{Linear} estimates the channel at each subcarrier between two target pilots by weighting their channel values according to the subcarrier's relative position in frequency, independently for each antenna.
    \item \textbf{Spline} fits a piecewise cubic curve through each antenna's target pilots, matching slopes and curvatures at interior pilot positions, and evaluates the curve at the missing subcarriers.
    \item \textbf{U-Net}~\cite{unet} extracts features at progressively coarser scales through downsampling and combines them with finer encoder features through skip connections during upsampling. We use a three-level U-Net to reconstruct dense target CSI from sparse target pilots.
    \item \textbf{CsiNet}~\cite{csinet} was designed for CSI feedback, with an encoder that compresses a channel matrix into a low-dimensional codeword and a decoder that recovers the matrix from that codeword. For cross-band reconstruction, we encode source CSI and target pilots in separate branches and decode their fused latent vectors into dense target CSI.
    \item \textbf{LWM}~\cite{LWM,lwmfull} trains a Transformer to infer masked channel patches from surrounding patches. Its encoder embeds source CSI and target pilots separately for fusion by the reconstruction head.
    \item \textbf{CSI-MAE}~\cite{csimae} encodes the visible patches of a partially masked CSI matrix and trains a lightweight decoder to recover the missing patches from their context. We reuse the pretrained encoder for both input bands and train a cross-band reconstruction head on the resulting features.
    \item \textbf{CSI-CLIP}~\cite{csiclip} uses contrastive learning to bring the embeddings of a channel impulse response (CIR) and its corresponding CSI closer together. For reconstruction, we use its ResNet-50 CSI branch to encode the source CSI and target pilots after RMS normalization.
    \item \textbf{WiFo}~\cite{WiFo} learns spatial, temporal, and frequency correlations by reconstructing masked patches of CSI tensors during pretraining. Our task provides one snapshot per band, so we repeat each snapshot along the time axis to match the encoder's temporal patch size.
\end{itemize}


\subsubsection{Evaluation Metrics}
Each test sample contains dense source-band CSI and sparse target-band pilots. The output is the dense target-band CSI. Unless otherwise noted, the target pilot lattice has frequency stride 8 and antenna stride 1 ($\rho=1/8$). In the main comparison and unseen-pair evaluation, source and target observations have independent complex white Gaussian noise, with source SNR and nominal target-pilot SNR both set to 15~dB. Both SNRs use the corresponding full-grid power as reference. The target-pilot SNR sweep holds the source SNR at 15~dB.


Within a scene--pair cell $c$ with test set $\mathcal{T}_c$, we report the pooled NMSE
\begin{equation}
    \label{eq:metric}
    \mathrm{NMSE}_c=10\log_{10}\frac{\sum_{i\in\mathcal{T}_c}\|\widehat{\bar{\mathbf{H}}}_{t,i}-\bar{\mathbf{H}}_{t,i}\|_F^2}{\sum_{i\in\mathcal{T}_c}\|\bar{\mathbf{H}}_{t,i}\|_F^2}\ \text{dB}.
\end{equation}

\subsection{Cross-Band CSI Reconstruction}
\label{sec:results}

\subsubsection{Reconstruction Across Frequency Pairs}
\label{sec:main}
Table~\ref{tab:main_results} shows that a single jointly trained model achieves the lowest NMSE on all six frequency pairs at $\rho=1/8$, with source SNR and nominal target-pilot SNR both at 15~dB. Relative to the best baseline in each column, the six gains average 3.03~dB with equal weight per pair. The largest gains occur on the two pairs with a 15~GHz target. On $2.4\rightarrow15$~GHz, the model reaches $-25.53$~dB compared with $-21.79$~dB for linear interpolation, a gain of 3.74~dB. On $3.5\rightarrow15$~GHz, it reaches $-25.58$~dB compared with $-21.79$~dB for the same baseline, a gain of 3.79~dB.

\begin{table}[!t]
\caption{Reconstruction NMSE (dB) with 15~dB source SNR and nominal 15~dB target-pilot SNR at $\rho=1/8$. All methods use matched test samples and noise draws.}
\label{tab:main_results}
\centering
\footnotesize
\setlength{\tabcolsep}{1.5pt}
\renewcommand{\arraystretch}{1.3}

\begin{tabular}{@{}
>{\raggedright\arraybackslash}m{0.170\linewidth}
>{\centering\arraybackslash}m{0.125\linewidth}
>{\centering\arraybackslash}m{0.125\linewidth}
>{\centering\arraybackslash}m{0.125\linewidth}
>{\centering\arraybackslash}m{0.125\linewidth}
>{\centering\arraybackslash}m{0.125\linewidth}
>{\centering\arraybackslash}m{0.125\linewidth}
@{}}
\hline
\textbf{Method}
& \textbf{$2.4{\to}15$}
& \textbf{$2.4{\to}28$}
& \textbf{$3.5{\to}15$}
& \textbf{$3.5{\to}28$}
& \textbf{$15{\to}28$}
& \textbf{$15{\to}40$} \\
\hline
\multicolumn{7}{@{}l}{\emph{Task-specific, per pair and scene}}\\
Linear & -21.79 & -16.14 & -21.79 & -15.71 & -16.14 & -9.38 \\
Spline & -19.61 & -11.67 & -19.61 & -10.31 & -11.67 & -4.26 \\
CsiNet & -9.85 & -5.97 & -9.85 & -6.88 & -6.57 & -1.06 \\
U-Net & -20.93 & -21.23 & -20.77 & -19.23 & -21.29 & -19.16 \\
\hline
\multicolumn{7}{@{}l}{\emph{Foundation models, joint over pairs}}\\
LWM & -20.30 & -17.10 & -20.48 & -21.21 & -17.83 & -18.08 \\
CSI-MAE & -20.20 & -16.78 & -20.32 & -23.10 & -16.63 & -23.79 \\
CSI-CLIP & -7.27 & -8.20 & -7.05 & -9.34 & -6.97 & -7.78 \\
WiFo & -20.59 & -16.38 & -20.17 & -18.03 & -17.30 & -17.71 \\
\hline
Proposed & \textbf{-25.53} & \textbf{-23.50} & \textbf{-25.58} & \textbf{-26.64} & \textbf{-23.68} & \textbf{-26.24} \\
\hline
\end{tabular}
\end{table}

\subsubsection{Zero-Shot Transfer to Unseen Frequency Pairs}
\begin{figure}[!t]
\centering
\includegraphics[width=\columnwidth]{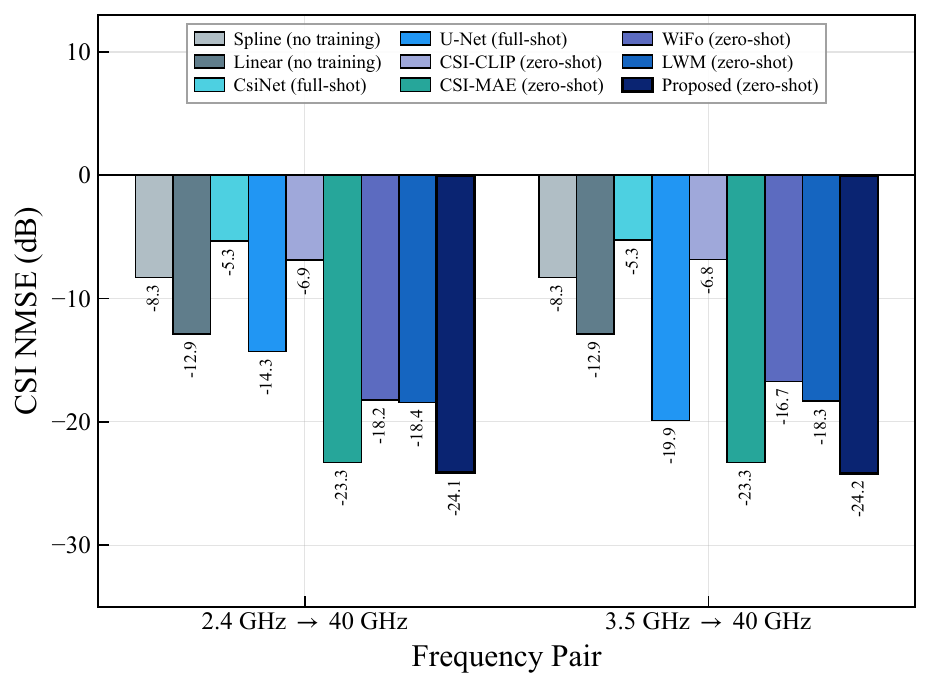}
\caption{Transfer to unseen pairs on EMB with source SNR and nominal target-pilot SNR both 15~dB. Pair-specific baselines are trained on the training split of each evaluated band pair. Zero-shot models are evaluated without fine-tuning on that pair. Interpolation is training-free.}
\label{fig:zero_shot_results}
\end{figure}

The same checkpoint reconstructs the 40~GHz channel on EMB from either a 2.4 or a 3.5~GHz source (Fig.~\ref{fig:zero_shot_results}). Fine-tuning included all three bands, with 40~GHz appearing as the target of $15\rightarrow40$~GHz. We held out both $2.4\rightarrow40$ and $3.5\rightarrow40$~GHz from fine-tuning for all jointly trained models. Under the pilot density and SNRs of Table~\ref{tab:main_results}, Fig.~\ref{fig:zero_shot_results} gives NMSEs of $-24.12$ and $-24.20$~dB on these new combinations. The closest baseline, zero-shot CSI-MAE, reaches $-23.27$~dB on both, giving margins of 0.85 and 0.93~dB, respectively.

\subsubsection{Sensitivity to Pilot and Source SNR}
\label{sec:source_noise}
\begin{figure*}[!t]
\centering
\subfloat[$2.4\rightarrow15$ GHz]{\includegraphics[width=0.45\textwidth]{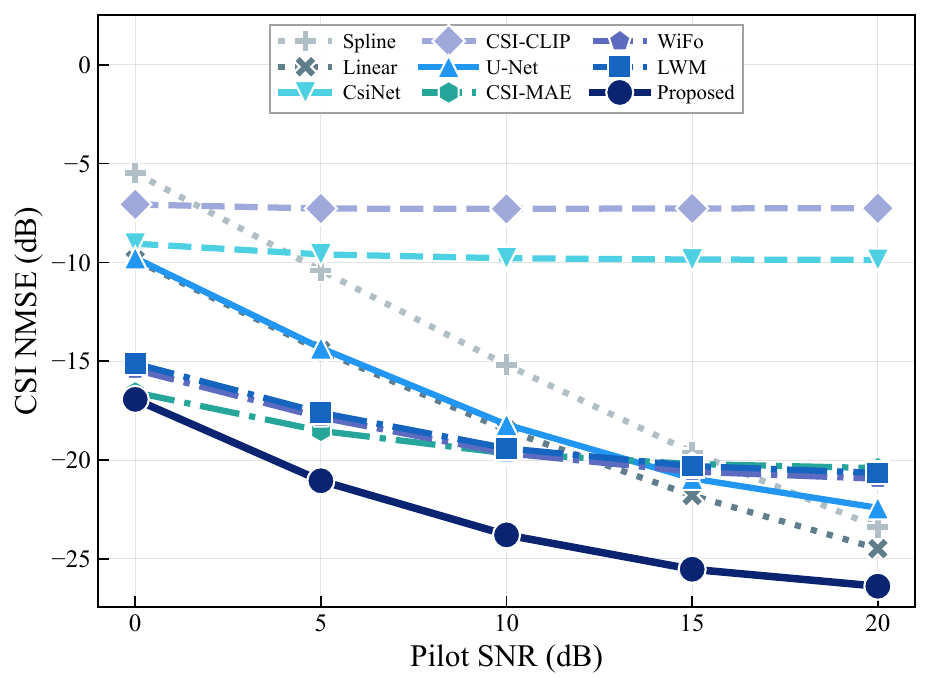}}\hfill
\subfloat[$2.4\rightarrow28$ GHz]{\includegraphics[width=0.45\textwidth]{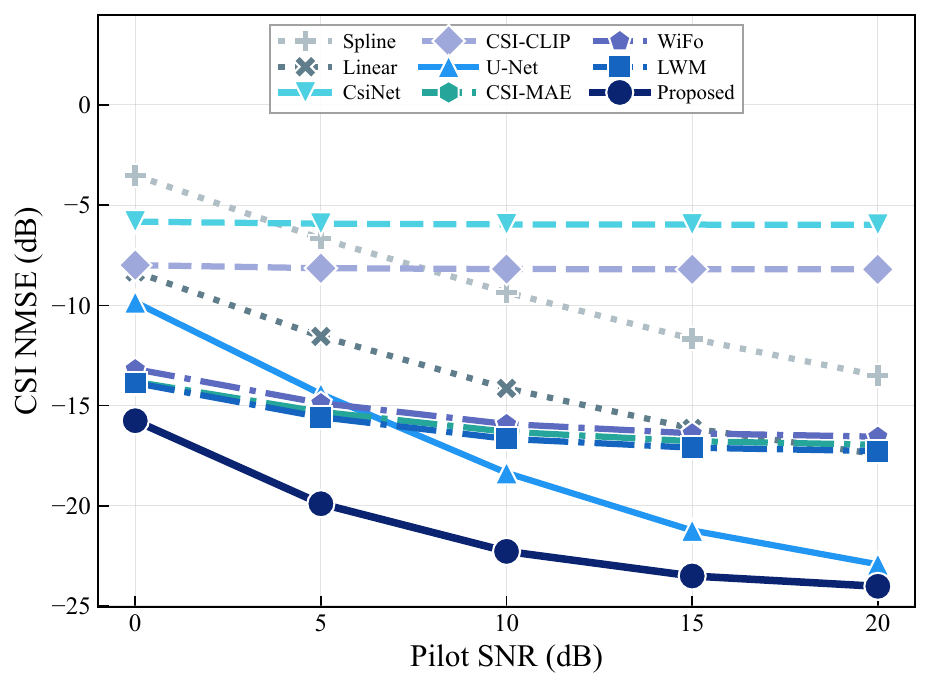}}
\caption{Reconstruction NMSE versus target-pilot SNR at 15~dB source SNR and $\rho=1/8$, averaged equally over EMB and InH.}
\label{fig:snr_results}
\end{figure*}

With source SNR fixed at 15~dB, the model continues to benefit from more accurate target pilots across the 0--20~dB pilot SNR sweep (Fig.~\ref{fig:snr_results}). At 20~dB, it reaches $-26.39$~dB on $2.4\rightarrow15$~GHz and $-24.02$~dB on $2.4\rightarrow28$~GHz. On the first pair, linear interpolation reaches $-24.49$~dB. On the second, the closest baseline, U-Net, reaches $-22.92$~dB. Both SNR sweeps keep the checkpoints and pilot lattice ($\rho=1/8$) fixed and weight EMB and InH equally. The pilot sweep uses the same test subsets as the main comparison.

\begin{figure*}[!t]
\centering
\subfloat[$2.4\rightarrow15$ GHz]{\includegraphics[width=0.45\textwidth]{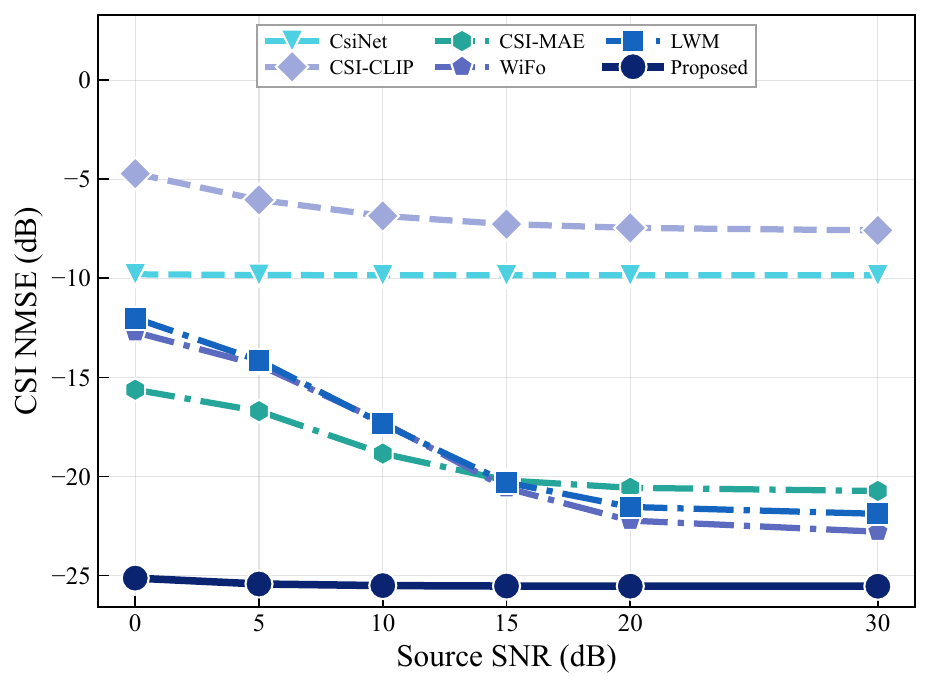}}\hfill
\subfloat[$2.4\rightarrow28$ GHz]{\includegraphics[width=0.45\textwidth]{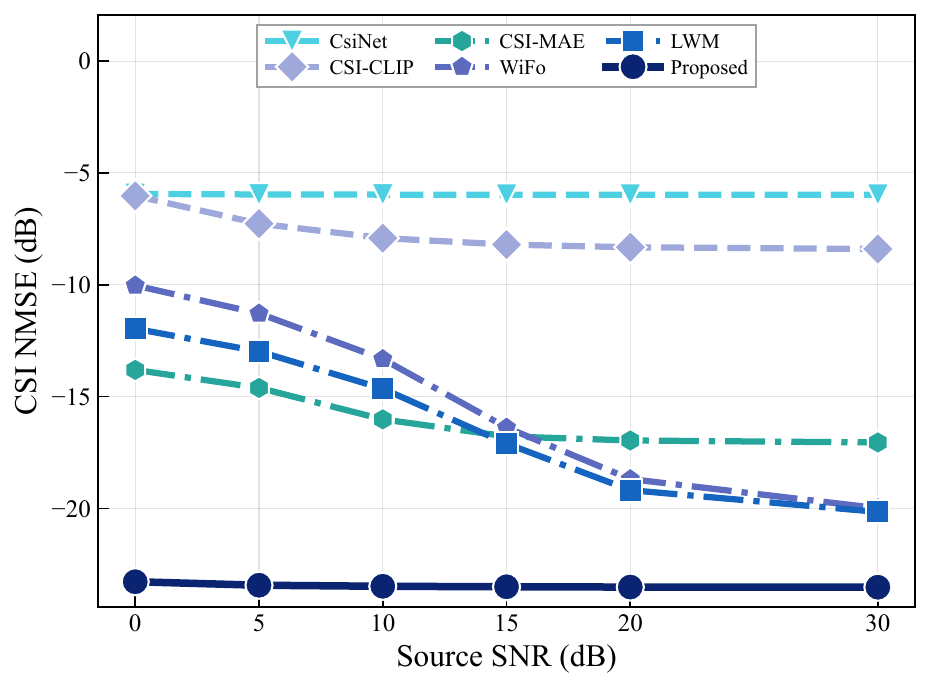}}
\caption{Reconstruction NMSE of source-aware methods versus source SNR at a nominal target-pilot SNR of 15~dB and $\rho=1/8$, averaged equally over EMB and InH.}
\label{fig:source_snr_results}
\end{figure*}

With target-pilot SNR fixed at a nominal 15~dB, the proposed model achieves the lowest NMSE among the source-aware methods at all six source SNRs in Fig.~\ref{fig:source_snr_results}. Its advantage is largest at 0~dB source SNR, where it reaches approximately $-25.1$~dB on $2.4\rightarrow15$~GHz and $-23.3$~dB on $2.4\rightarrow28$~GHz, about 9.5~dB below CSI-MAE, the closest baseline on both pairs. Raising source SNR from 0 to 30~dB improves the proposed model's NMSE by less than 0.5~dB on either pair. At 30~dB, the proposed model retains a lead of approximately 2.7~dB over WiFo on the 15~GHz target and 3.4~dB over LWM on the 28~GHz target.

\subsubsection{Ablation Study}
\begin{figure}[!t]
\centering
\includegraphics[width=0.85\columnwidth]{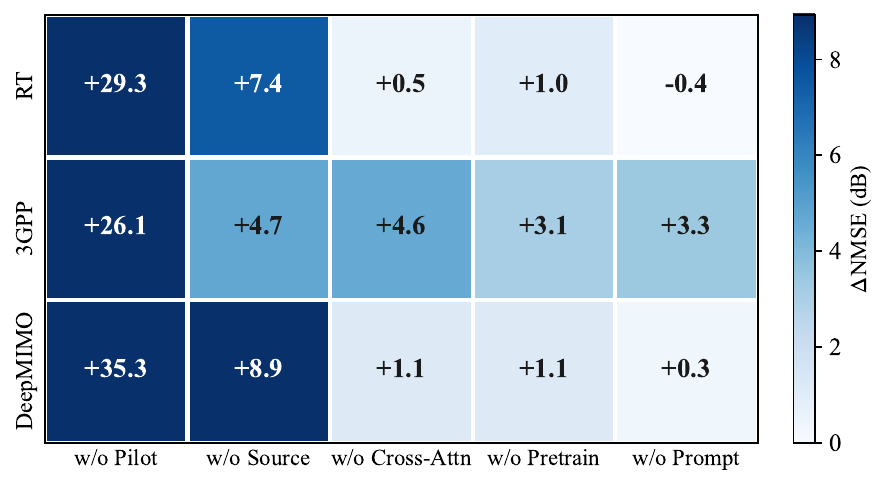}
\caption{Ablation study for cross-band CSI reconstruction with noiseless target-band pilots. Each cell reports the change in reconstruction NMSE (dB) relative to the full model for the indicated ablation and data source. Positive values indicate higher error.}
\label{fig:ablation_results}
\end{figure}

The ablation in Fig.~\ref{fig:ablation_results} measures what each observation contributes under a common split and pilot mask, with noiseless target pilots. Removing the pilots raises NMSE by 26--35~dB across the three data sources. Starting from target pilots alone, adding source CSI reduces NMSE by 7.4~dB on RT, 4.7~dB on 3GPP InH, and 8.9~dB on DeepMIMO. The pilot-only variant uses the pretraining forward pass.

The InH row of Fig.~\ref{fig:ablation_results} shows the largest gains from cross-attention, RF prompts, and pretraining. There, removing cross-attention raises NMSE by 4.6~dB, removing RF prompts by 3.3~dB, and removing pretraining by 3.1~dB. On RT and DeepMIMO, each of these changes shifts NMSE by at most 1.1~dB. Across all 14 scene--pair cells, the full model averages $-29.45$~dB, compared with $-27.38$~dB without cross-attention and $-28.37$~dB when either RF prompts or pretraining is removed individually.

\subsubsection{Model Scale}
\label{sec:scale}
The gain from increasing model size depends on target pilot density (Table~\ref{tab:scale_matched}). With source and nominal target-pilot SNRs both at 15~dB, B (40.7M parameters) improves on S (7.7M) by 1.11~dB at $\rho=1/4$ and 1.06~dB at $\rho=1/8$. The margin narrows to 0.68~dB at $\rho=1/16$ and 0.29~dB at $\rho=1/32$.

\begin{table}[!t]
\caption{Six-pair mean CSI NMSE on the whole test scenes, with source and target-pilot SNR both 15~dB.}
\label{tab:scale_matched}
\centering
\footnotesize
\renewcommand{\arraystretch}{1.3}
\begin{tabular}{@{}ccccc@{}}
\hline
\textbf{Density} & \textbf{S (7.7M)} & \textbf{B (40.7M)}  \\
\hline
$1/4$ & $-23.30$ & $\mathbf{-24.41}$  \\
$1/8$ & $-23.17$ & $\mathbf{-24.23}$  \\
$1/16$ & $-20.83$ & $\mathbf{-21.51}$  \\
$1/32$ & $-13.69$ & $\mathbf{-13.98}$  \\
\hline
\end{tabular}
\end{table}



\subsubsection{Inference Cost}
Table~\ref{tab:complexity} compares the cost of reconstructing a single target channel on $3.5\rightarrow28$~GHz in single precision on an RTX~4090. The proposed model uses 40.70M parameters and 6.28~GFLOPs per sample, with a latency of 8.88~ms and peak GPU memory of 204~MB. CSI-MAE, the closest baseline in reconstruction accuracy on this pair, takes 6.26~ms and uses 455~MB. The proposed model therefore uses 251~MB less peak memory and takes 2.62~ms longer per sample while improving NMSE by 3.54~dB (Table~\ref{tab:main_results}).

\begin{table}[!t]
\caption{Inference cost on $3.5\rightarrow28$~GHz (RTX 4090, fp32).}
\label{tab:complexity}
\centering
\footnotesize
\setlength{\tabcolsep}{2.5pt}
\renewcommand{\arraystretch}{1.3}
\begin{tabular}{@{}
>{\raggedright\arraybackslash}m{0.170\linewidth}
>{\centering\arraybackslash}m{0.130\linewidth}
>{\centering\arraybackslash}m{0.130\linewidth}
>{\centering\arraybackslash}m{0.160\linewidth}
>{\centering\arraybackslash}m{0.170\linewidth}
>{\centering\arraybackslash}m{0.130\linewidth}
@{}}
\hline
\textbf{Method} & \textbf{Params (M)} & \textbf{FLOPs (G)} & \textbf{Latency (ms)}  & \textbf{Peak Mem. (MB)} \\
\hline
CsiNet & 18.64 & 0.10 & 0.56  & 85 \\
U-Net & 1.93 & 2.31 & 1.21  & 28 \\
LWM & 4.88 & 7.79 & 10.68  & 137 \\
CSI-MAE & 114.36 & 6.70 & 6.26  & 455 \\
CSI-CLIP & 11.31 & 1.37 & 4.97  & 64 \\
WiFo & 24.02 & 21.37 & 4.25  & 114 \\
Proposed & 40.70 & 6.28 & 8.88 & 204 \\
\hline
\end{tabular}
\end{table}

\subsection{Downstream Tasks}
\label{sec:downstream_results}

The two downstream tasks test whether the reconstruction backbone transfers beyond the task it was trained for. CSI feedback observes the target channel itself and must compress it into a short bitstream; source-only beam prediction observes another band and must output a discrete label. Both reuse the reconstruction checkpoint evaluated in Section~\ref{sec:results}.

\subsubsection{CSI Feedback}
\label{sec:feedback_results}

\emph{Setup.} We use all 62,482 samples of LA, a scene included in backbone training, at 28~GHz ($N_c=128$, $8\times8$ UPA), split at random with a fixed seed into 49,985 training, 6,248 validation, and 6,249 test samples. The UE observes the clean channel unless stated otherwise, the feedback link is error-free, and every budget $B$ includes the 16-bit RMS code, which is the only scale information at the BS. The latent has 320 entries quantized to 4~bits each; transmitting the first 32, 64, 128, 192, 256, or 320 entries gives total budgets of 144, 272, 528, 784, 1040, and 1296~bits. 
We compare three kinds of codecs.
\begin{itemize}
\item \emph{Fixed-rate task-specific codecs:} CsiNet~\cite{csinet} and CRNet~\cite{crnet}, ported from the authors' code to $128\times64$ inputs with all delay--angle coefficients, a tanh bottleneck, and the same four-bit uniform quantizer. A separate model is trained for each of $B\in\{144,528,1296\}$.
\item \emph{Multi-rate task-specific codecs:} OFSQ~\cite{ofsq} and OVQ~\cite{ovq}, built on CRNet with ordered finite-scalar and ordered vector quantization of a 512-dimensional latent in 128 four-dimensional groups, coded with 10~bits per group, and trained by nested dropout so that one model serves all budgets.
\item \emph{Adapted foundation models:} the published WiFo and LWM encoders with a common new codec, a 320-dimensional latent quantized like ours with the same prefix scheme, and a common decoder made of a linear layer and CRNet decoder blocks. LWM required a stabilized adapter, i.e., a down-scaled input projection, a non-affine normalization of the latent, and a 0.1 encoder learning-rate ratio, to avoid quantizer saturation.
\end{itemize}

\begin{figure}[!t]
\centering
\includegraphics[width=0.9\columnwidth]{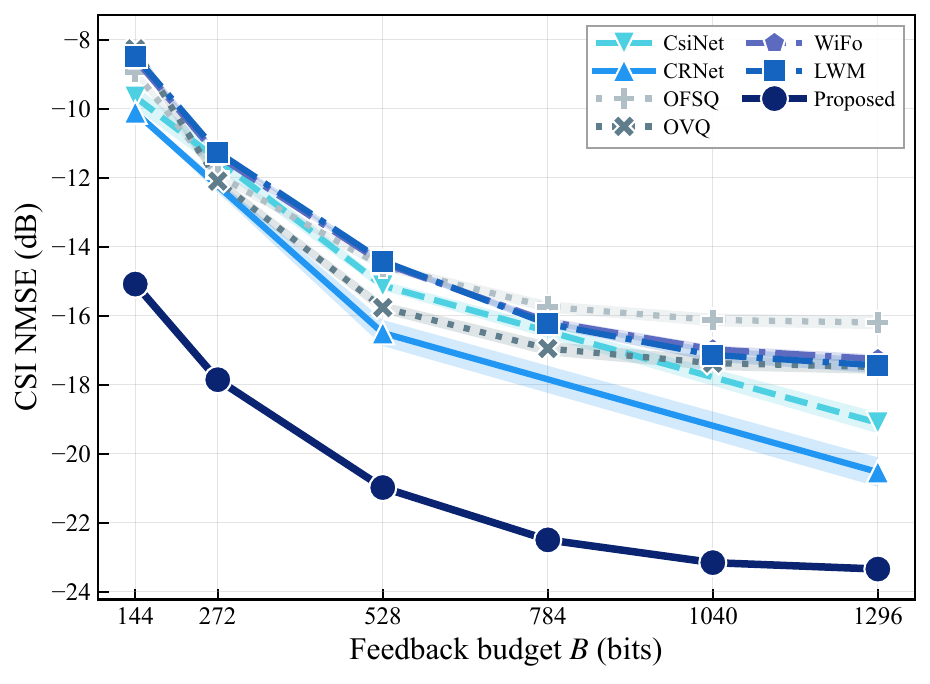}
\caption{Feedback NMSE versus total budget on LA at 28~GHz (clean UE observation; lines show the mean over three seeds and shaded bands $\pm1$ standard deviation). CsiNet and CRNet are trained per budget; the other methods use one model for all budgets.}
\label{fig:fb_budget}
\end{figure}

Fig.~\ref{fig:fb_budget} shows that our codec achieves the lowest NMSE at every evaluated budget. 
At 144, 528, and 1296~bits it reaches $-15.08$, $-20.98$, and $-23.34$~dB, against $-10.10$, $-16.49$, and $-20.53$~dB for the strongest baseline, the per-budget CRNet; the margin thus shrinks from 5.0 to 2.8~dB as the budget grows. The ordered baselines and the adapted foundation models saturate near $-16$ to $-17.5$~dB above 784~bits, whereas the per-budget CRNet keeps improving. For the proposed codec, a separately trained 1296-bit model reaches $-25.82$~dB, 2.5~dB better than the shared model, while at 144 and 528~bits the shared model is as good as or better than the fixed-rate one ($-15.08$ vs.\ $-14.88$~dB and $-20.98$ vs.\ $-20.74$~dB). 
At 528~bits, WiFo and LWM reach $-14.47$ and $-14.41$~dB, respectively, compared with $-15.12$~dB for CsiNet.


\begin{figure}[!t]
\centering
\includegraphics[width=0.9\columnwidth]{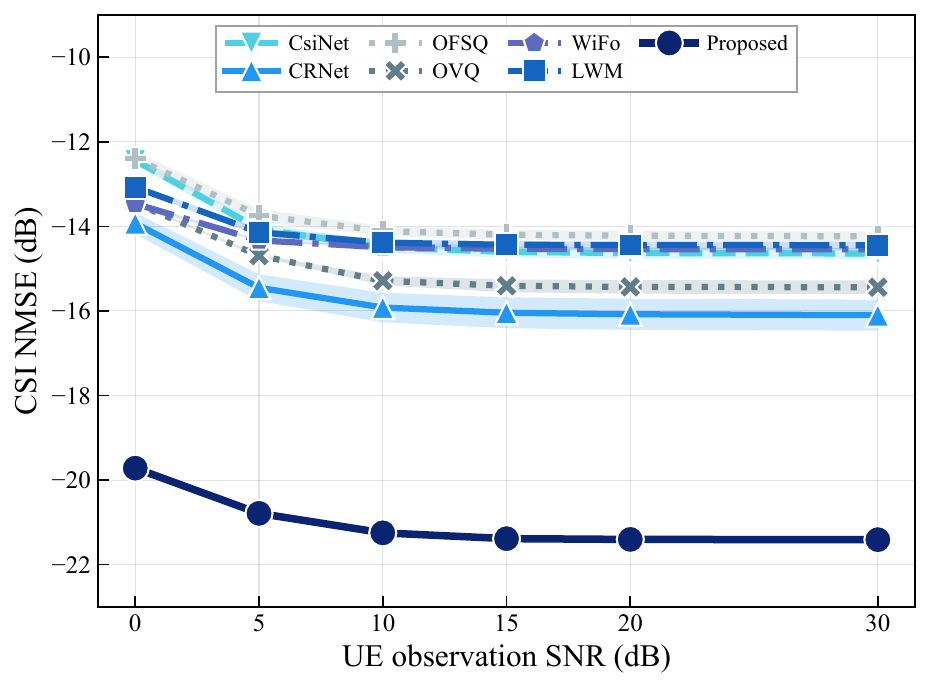}
\caption{Feedback NMSE at 528~bits versus UE observation SNR after mixed-SNR adaptation (clean reconstruction target; mean over three seeds with $\pm1$ standard-deviation bands).}
\label{fig:fb_noise}
\end{figure}

Fig.~\ref{fig:fb_noise} lets the UE observe $\tilde{\mathbf{H}}=\mathbf{H}+\mathbf{N}$ after each codec has been adapted with mixed SNRs as in Section~\ref{sec:feedback_method}, with the clean channel as target and one fixed noise realization shared by all methods. 
The proposed codec loses 1.7~dB from 30 to 0~dB, reaching $-19.72$~dB at 0~dB, whereas the best baseline, CRNet, reaches $-13.93$~dB there. Since the target is clean, the codec also denoises. Before mixed-SNR adaptation, the codec trained on clean data reached $-8.27$~dB at 0~dB, a larger relative drop than CRNet ($-7.75$~dB) despite its better clean accuracy. 
The standard deviations reflect model seeds only, conditional on one noise realization.

\begin{table}[!t]
\caption{Feedback codec cost and accuracy at 528 bits. FLOPs are counted per sample for the encoder (UE) and decoder (BS) networks, excluding transforms.}
\label{tab:fb_cost}
\centering
\footnotesize
\setlength{\tabcolsep}{3pt}
\renewcommand{\arraystretch}{1.3}
\begin{tabular}{@{}lrrrr@{}}
\hline
\textbf{Method} & \textbf{Params (M)} & \textbf{UE GFLOPs} & \textbf{BS GFLOPs} & \textbf{NMSE (dB)} \\
\hline
CsiNet & 4.21 & 0.005 & 0.057 & $-15.12\pm0.14$ \\
CRNet & 4.21 & 0.007 & 0.050 & $-16.49\pm0.38$ \\
OFSQ & 16.80 & 0.019 & 0.063 & $-14.56\pm0.13$ \\
OVQ & 16.80 & 0.020 & 0.063 & $-15.76\pm0.16$ \\
WiFo & 38.98 & 16.282 & 0.056 & $-14.47\pm0.06$ \\
LWM & 28.70 & 4.101 & 0.056 & $-14.41\pm0.10$ \\
Proposed & 56.45 & 2.119 & 2.051 & $\mathbf{-20.98\pm0.02}$ \\
\hline
\end{tabular}
\end{table}

Table~\ref{tab:fb_cost} reports parameter counts and computational cost. The proposed codec has 56.45M parameters and requires about 2~GFLOPs on each side, about 40 times more at the BS than the convolutional decoders. At the UE it is cheaper than the adapted foundation models, whose encoders run on many more tokens: 16.3~GFLOPs for WiFo and 4.1~GFLOPs for LWM. Compared with CRNet, the proposed codec reduces the NMSE by 4.49~dB at 528~bits while increasing UE computation from 0.007 to 2.119~GFLOPs and BS computation from 0.050 to 2.051~GFLOPs.

\subsubsection{Source-Only Beam Prediction}
\label{sec:beam_results}

\begin{figure}[!t]
\centering
\includegraphics[width=0.9\columnwidth]{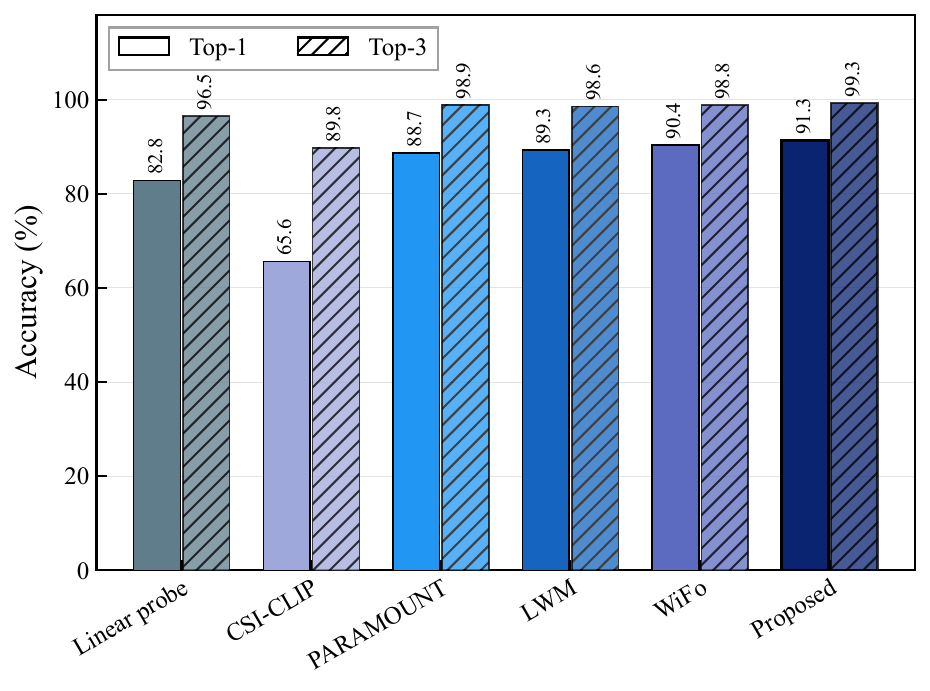}
\caption{Source-only beam prediction on the LA test split at 15~dB source SNR, averaged equally over six band pairs. Solid: Top-1; hatched: Top-3.}
\label{fig:beam_acc}
\end{figure}

\begin{figure*}[!t]
\centering
\subfloat[Top-1 accuracy]{\includegraphics[width=0.45\textwidth]{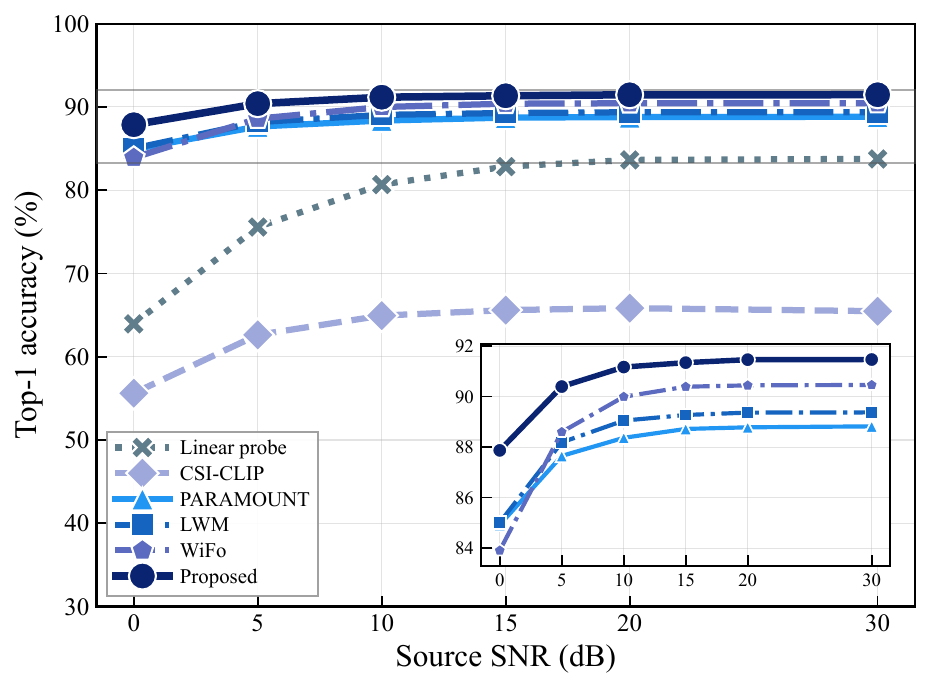}}\hfill
\subfloat[Top-3 accuracy]{\includegraphics[width=0.45\textwidth]{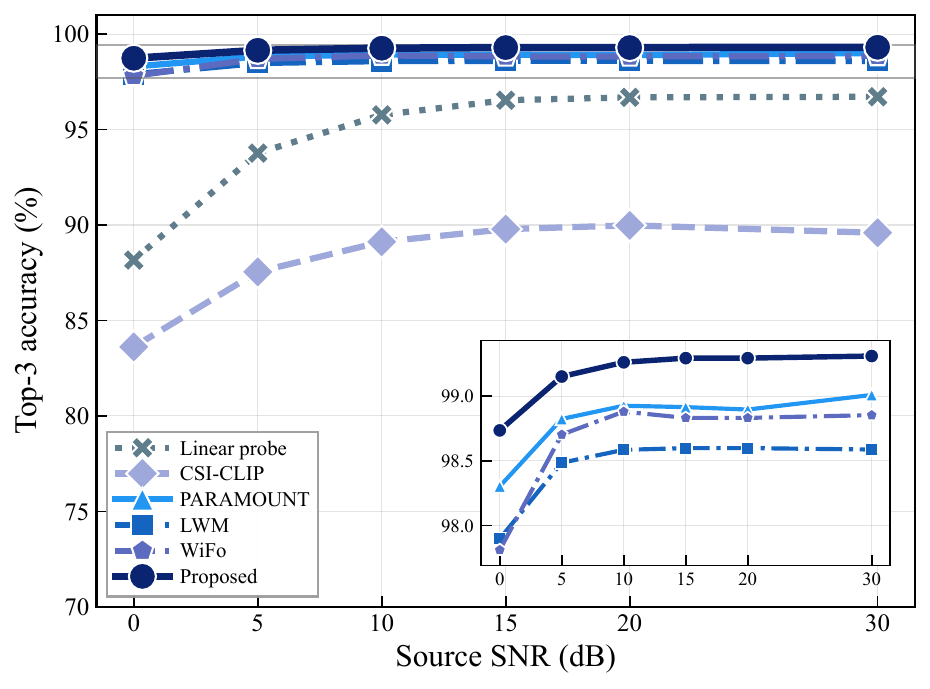}}
\caption{Source-only beam prediction accuracy versus source SNR on the LA test split, averaged equally over six band pairs. Models are trained with source SNR drawn from 0--30~dB; the same noise realization is scaled to each test SNR. The insets enlarge the four leading methods, marked by the gray boxes.}
\label{fig:beam_snr}
\end{figure*}

\emph{Setup.} All beam-prediction experiments use the LA subset, partitioned into disjoint training, validation, and test sets following the same procedure as the CSI-feedback experiment in Section~\ref{sec:feedback_results}. We consider six source--target pairs. All methods use the same data partition. The source CSI is corrupted with SNR drawn from 0--30~dB during training, and the label is the strongest beam of the target DFT codebook computed from the clean target channel, as defined in Section~\ref{sec:downstream_model}. Zero-power targets are excluded. Top-1 and Top-3 accuracies are computed on the test set for each pair and then averaged with equal weights over the six pairs. The predictor receives only source CSI and RF metadata. We compare the following six methods:
\begin{itemize}
\item \emph{Per-pair baseline trained from scratch:} PARAMOUNT~\cite{paramount}, with its angle--delay transform extended from a linear to a planar array.
\item \emph{Linear probe:} the frozen reconstruction encoder trained with mixed pilot densities with mean pooling and a per-pair linear classifier.
\item \emph{Adapted foundation models:} LWM, WiFo, and CSI-CLIP, initialized from their published encoder checkpoints and equipped with pooling, a source-metadata embedding, and the same target-metadata embedding and masked classifier as the proposed predictor. Each model is trained jointly over the six pairs.
\item \emph{Proposed predictor:} the adaptation in Section~\ref{sec:beam_method}, initialized from the reconstruction checkpoint and fine-tuned jointly over the six pairs.
\end{itemize}
The joint models use AdamW with learning rates of $10^{-5}$ for the encoder and $10^{-3}$ for the head, an effective batch size of 256, and at most 100 epochs. Checkpoints are selected by validation cross-entropy, with one training seed per method.

Fig.~\ref{fig:beam_acc} shows that the proposed predictor reaches 91.34\% Top-1 accuracy at 15~dB source SNR, followed by WiFo at 90.39\%, LWM at 89.27\%, and PARAMOUNT at 88.72\%. The Top-1 improvements over WiFo, LWM, and PARAMOUNT are 0.95, 2.07, and 2.62 percentage points, respectively. The linear probe reaches 82.83\%, while CSI-CLIP reaches 65.60\%. For Top-3, the proposed predictor reaches 99.29\%, and PARAMOUNT, LWM, and WiFo all exceed 98.5\%. Thus, the separation among these four methods is larger in selecting the single strongest beam than in producing a three-beam candidate set. The proposed predictor and the adapted foundation models use one network across all six pairs, whereas PARAMOUNT and the linear probe use a separate classifier for each pair.

Fig.~\ref{fig:beam_snr} evaluates all six methods at source SNRs of 0, 5, 10, 15, 20, and 30~dB using fixed checkpoints and matched noise realizations. The proposed predictor gives the highest Top-1 and Top-3 accuracies at every tested SNR. At 0~dB, it reaches 87.87\% Top-1, compared with 85.01\% for LWM, 84.92\% for PARAMOUNT, and 83.90\% for WiFo. The linear probe drops to 63.96\% Top-1 at the same SNR. Raising the source SNR from 0 to 30~dB increases the proposed predictor's Top-1 accuracy by 3.60 percentage points to 91.47\%, while its Top-3 accuracy stays above 98.7\% throughout the sweep.

\section{Conclusion}
\label{sec:conclusion}

In this paper, we presented FoCI-UniX, a foundation model for cross-band
CSI reconstruction with source-band CSI and sparse target-band pilots as inputs.
By representing heterogeneous bands on a fixed-size PADS grid, fusing source and pilot
features, and using RF metadata as auxiliary conditioning, the model learns one
reconstruction function across multiple frequency pairs.
Mixed-density training lets one model serve pilot densities from 1/4 to 1/32. The same backbone yields a multi-rate feedback codec that outperforms task-specific and adapted foundation-model codecs at each feedback budget, and a single beam predictor that achieves 91.3\% Top-1 and 99.3\% Top-3 accuracy across six band pairs on LA at 15~dB source SNR. At 15~dB source and nominal target-pilot SNR, the reconstruction model improves on the strongest baseline for each supervised pair by 3.03~dB on average and on the strongest unseen-pair baseline by about 0.9~dB.
These results suggest
that common PADS-based representations with
RF conditioning can reduce pair-specific adaptation while preserving practical inference latency and peak memory. Future work will
relax the requirement of synchronized source-band CSI and validate the approach
on measured multi-band channels.

\bibliographystyle{IEEEtran}
\bibliography{references}

\end{document}